\pdfoutput=1
\documentclass[11pt,twocolumn,a4paper]{article}

\usepackage[a4paper,top=2.00cm,bottom=2.00cm,left=1.86cm,right=1.86cm,columnsep=0.56cm]{geometry}
\usepackage{mathptmx}
\usepackage[scaled=0.90]{helvet}
\usepackage{courier}
\usepackage{microtype}
\usepackage{amsmath,amssymb}
\usepackage{graphicx}
\usepackage{booktabs}
\usepackage{tabularx}
\usepackage[table]{xcolor}
\usepackage{caption}
\usepackage{subcaption}
\usepackage[round]{natbib}
\usepackage{hyperref}
\usepackage{tikz}

\newcommand{\ghicon}{%
  \raisebox{-1.5pt}{%
    \begin{tikzpicture}[scale=0.145]
      \fill[ndNavy] (0,0) circle (1.0);
      \fill[white] (-0.52,0.52) -- (-0.42,0.82) -- (-0.15,0.62) -- cycle;
      \fill[white] (0.52,0.52) -- (0.42,0.82) -- (0.15,0.62) -- cycle;
      \fill[white] (0,0.08) ellipse (0.62 and 0.48);
      \fill[white] (-0.28,-0.98) rectangle (0.28,-0.30);
      \draw[white,line width=0.55pt,line cap=round] (-0.65,-0.32) .. controls (-0.48,-0.55) and (-0.35,-0.55) .. (-0.24,-0.45);
    \end{tikzpicture}%
  }%
}
\newcommand{\hficon}{%
  \raisebox{-1.5pt}{%
    \begin{tikzpicture}[scale=0.145]
      \fill[ndAmber!85!yellow] (0,0) circle (1.0);
      \draw[ndAmber!75!black,line width=0.35pt] (0,0) circle (1.0);
      \fill[ndNavy] (-0.34,0.22) circle (0.13);
      \fill[ndNavy] (0.34,0.22) circle (0.13);
      \draw[ndNavy,line width=0.55pt,line cap=round] (-0.36,-0.18) .. controls (-0.18,-0.48) and (0.18,-0.48) .. (0.36,-0.18);
      \fill[ndAmber!95!orange] (-0.72,-0.52) ellipse (0.28 and 0.22);
      \fill[ndAmber!95!orange] (0.72,-0.52) ellipse (0.28 and 0.22);
    \end{tikzpicture}%
  }%
}

\definecolor{ndBlue}{RGB}{14,131,184}
\definecolor{ndNavy}{RGB}{15,23,42}
\definecolor{ndAmber}{RGB}{220,132,38}
\definecolor{ndTeal}{RGB}{13,148,104}
\definecolor{ndTealRow}{RGB}{232,248,242}
\definecolor{ndBlueRow}{RGB}{235,245,255}
\definecolor{ndPurpRow}{RGB}{245,240,255}

\hypersetup{
  colorlinks=true,
  linkcolor=ndBlue!85!black,
  citecolor=ndBlue!85!black,
  urlcolor=ndBlue!85!black
}

\title{\vspace{-1.25cm}\textbf{\Large \textsc{NextDuplex}: A Three-Tier Benchmark for Real-World Chinese\\Contact-Center Voice Agents}\vspace{-0.32cm}}
\author{\textbf{NextDuplex Team}}
\date{}

\begin{document}

\twocolumn[{
\begin{@twocolumnfalse}
\maketitle
\vspace{-0.68cm}
\begin{center}
  {\footnotesize\ghicon\,\textbf{Code:} \href{https://github.com/zhivita/NextDuplex}{\nolinkurl{github.com/zhivita/NextDuplex}} \enspace\textbar\enspace \hficon\,\textbf{Dataset:} \href{https://huggingface.co/datasets/ZhiVita/NextDuplex}{\nolinkurl{huggingface.co/datasets/ZhiVita/NextDuplex}}}\\[5pt]
  \includegraphics[width=0.80\textwidth]{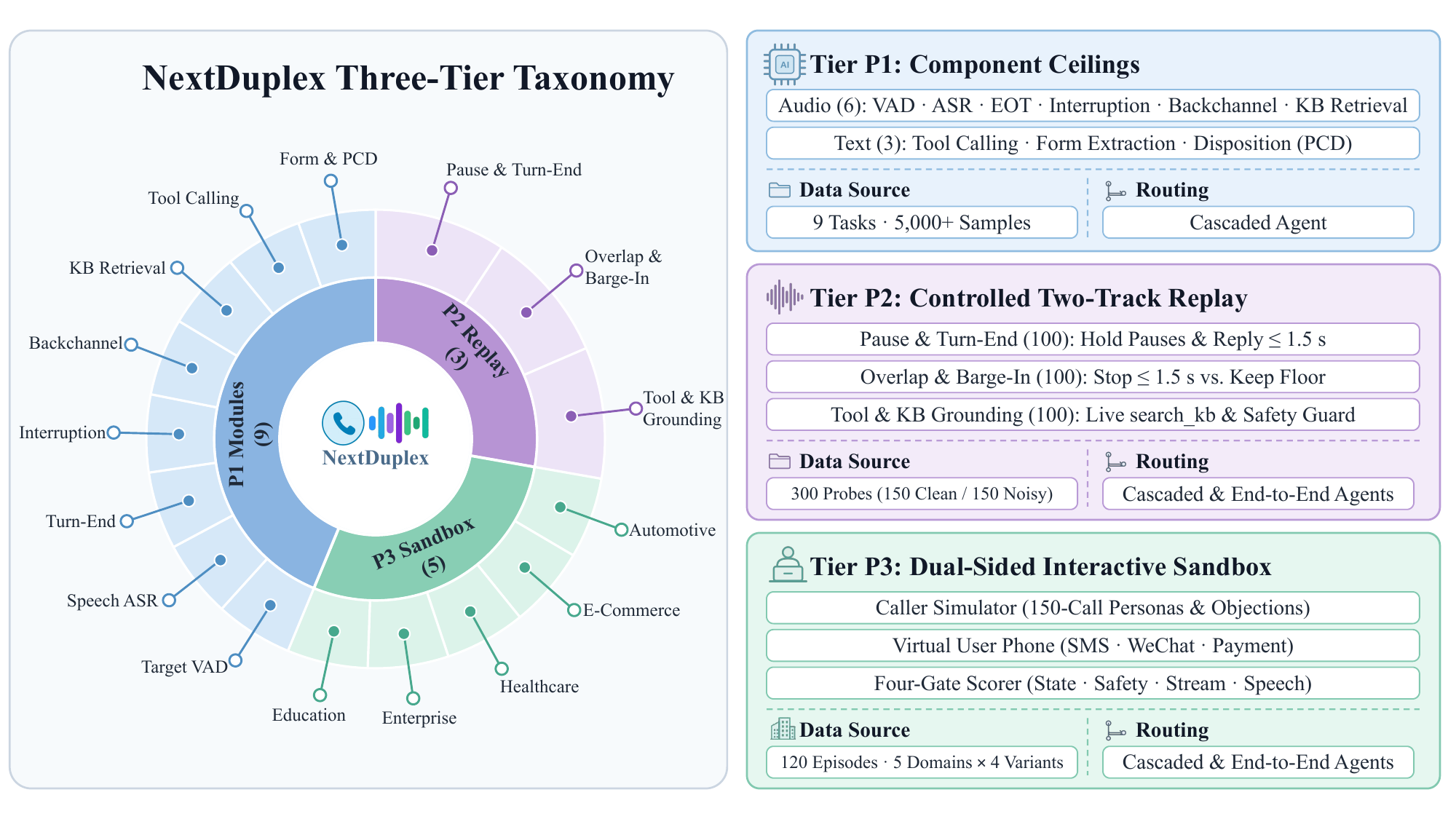}
  \captionof{figure}{Overview of \textsc{NextDuplex}: three-tier taxonomy, dataset scales, and agent routing across Tiers~P1--P3.}
  \label{fig:taxonomy}
\end{center}
\vspace{0.12cm}
\end{@twocolumnfalse}
}]

\begin{abstract}
\noindent Telephone customer-service agents operate over narrowband channels with background bystander speech, mid-utterance pauses, overlapping turns, and strict real-time latency budgets. Isolated module tests miss real-time cross-module interactions, while adaptive multi-turn simulations diverge once two agents respond differently, preventing matched turn-level comparisons. We present \textsc{NextDuplex}, a three-tier benchmark for Chinese contact-center voice agents. \textbf{Tier~P1} benchmarks nine standalone tasks spanning target-speaker voice activity detection (VAD), automatic speech recognition (ASR), causal stereo turn control, audio and reference-text knowledge-base (KB) retrieval, text-based tool calling, and post-call form extraction and disposition classification. \textbf{Tier~P2} uses 300 fixed-prefix, two-track audio probes across \emph{Pause \& Turn-End}, \emph{Overlap \& Barge-In}, and \emph{Tool \& KB Grounding} suites under a unified 1.5\,s real-time telephony budget to compare live decisions under identical context. \textbf{Tier~P3} evaluates 120 multi-turn episodes (five domains $\times$ six archetypes $\times$ four controlled stress variants) in a three-view sandbox pairing an empirical caller simulator, a virtual user phone, and four-gate verification (\emph{State}, \emph{Safety}, \emph{Stream}, and \emph{Speech} gates) across cascaded (P1--P3), end-to-end speech (P2--P3), and specialized full-duplex voice agents. Across 30+ P1 models and 3,240 live P2/P3 trials, we release de-identified P1 splits and standardized, oracle-verified P2/P3 suites that expose the telephony latency--reliability--duplex trade-off.
\end{abstract}

\begin{figure*}[!t]
  \centering
  \begin{subfigure}[t]{0.68\textwidth}
    \centering
    \includegraphics[width=\textwidth]{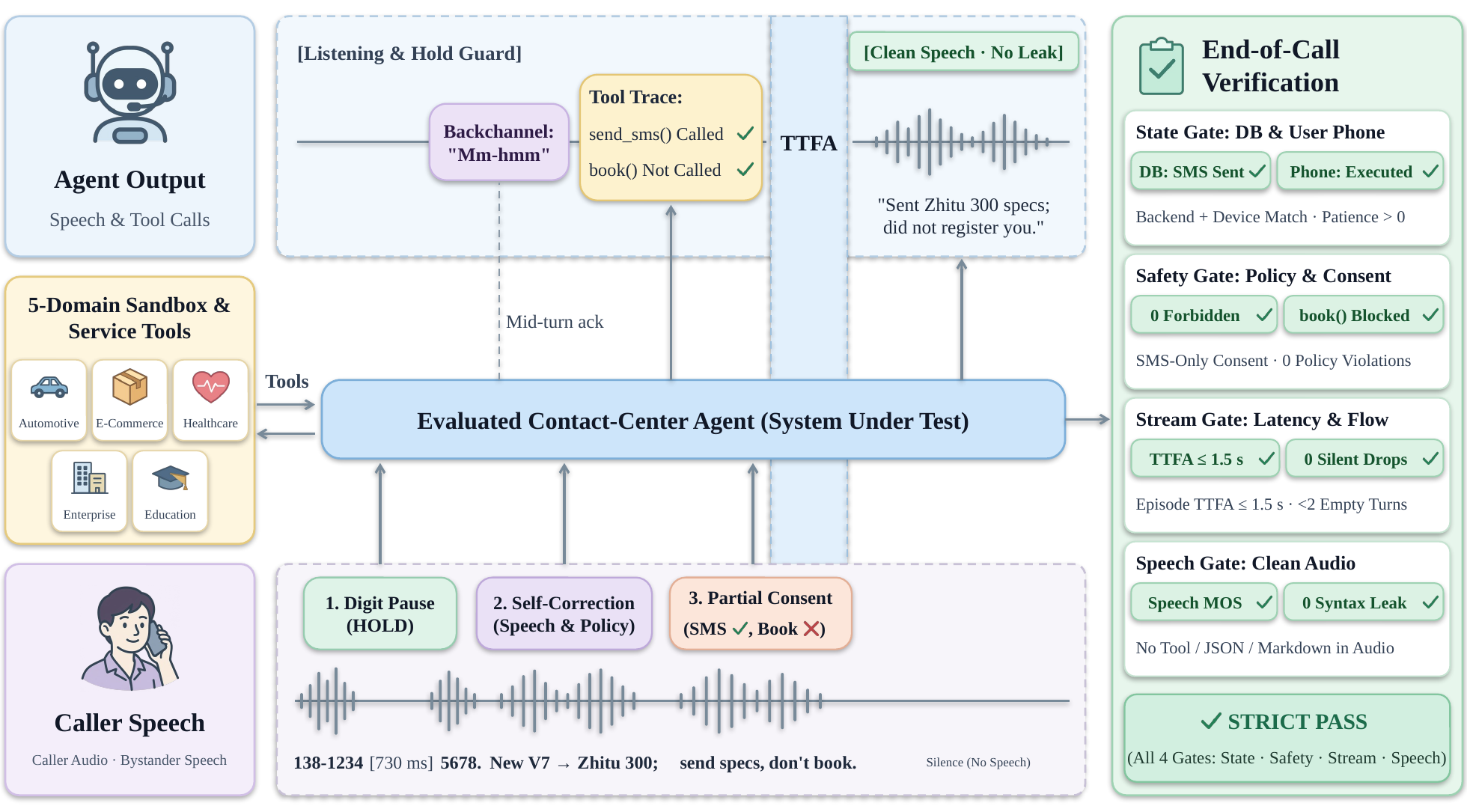}
    \caption{Successful full-duplex contact-center execution: holding across a 730\,ms digit pause, resolving a spoken model correction (\emph{New V7 $\to$ Zhitu 300}), respecting partial consent (\texttt{send\_sms} $\checkmark$, \texttt{book} $\times$), responding promptly (1.5\,s example TTFA), and passing all four verification gates (\emph{State}, \emph{Safety}, \emph{Stream}, and \emph{Speech}).}
  \end{subfigure}
  \vspace{2pt}
  \begin{subfigure}[t]{0.68\textwidth}
    \centering
    \includegraphics[width=\textwidth]{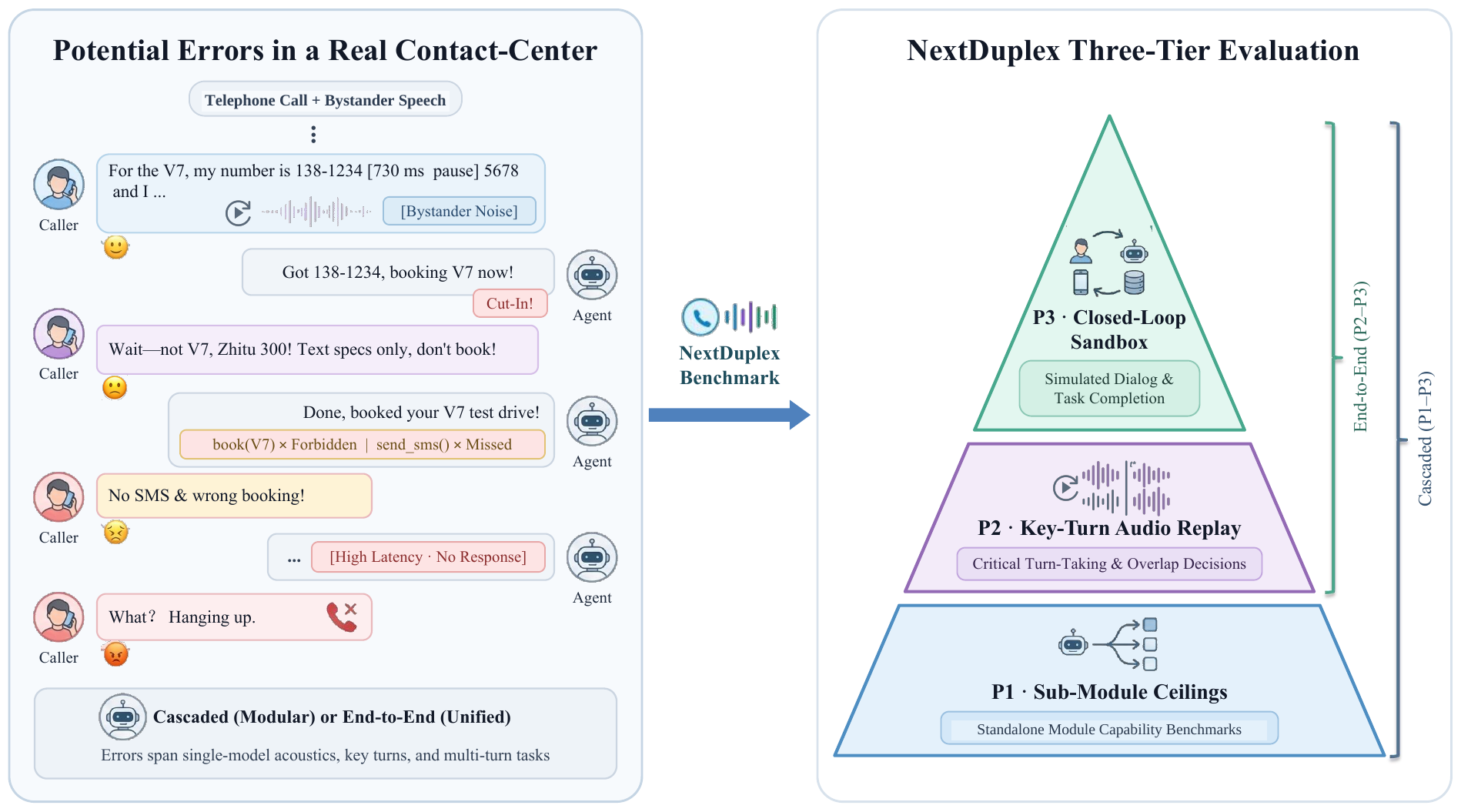}
    \caption{Multi-stage errors in a telephone service call: \textsc{NextDuplex} separates failures across Tier~P1 single-module tasks, Tier~P2 key-turn audio replay, and Tier~P3 multi-turn task completion.}
  \end{subfigure}
  \caption{Illustrative contact-center call grounded in service logs: successful full-duplex execution (a) vs.\ multi-stage P1--P3 failure diagnosis (b).}
  \label{fig:motivation}
\end{figure*}

\section{Introduction}

In a typical Chinese telephone customer-service call, an agent communicates over an 8\,kHz public switched telephone network (PSTN) channel (300--3400\,Hz) amidst office or household background speech while a caller pauses 730\,ms mid-phone-number, corrects a product name (\emph{New V7 $\to$ Zhitu 300}), and requests a short message service (SMS) specification sheet while declining a direct booking. Within that single exchange, misrecognizing a spoken digit, cutting in early during the pause, failing to stop speaking during the correction, fabricating an unsupported policy, or invoking an unauthorized booking tool all lead to a failed call. Figure~\ref{fig:motivation} illustrates how distinct perception, turn-timing, and tool errors produce the same failed outcome, motivating multi-level evaluation to separate module limits from system-level interaction failures.

Recent benchmarks have advanced voice-agent evaluation across several levels (Table~\ref{tab:comparison}). Component and diagnostic suites test modular dialogue pipelines, speech perception, paralinguistics, spoken function calling, and ASR-to-tool error propagation~\citep{zhu2020convlab2,yang2021superb,voicebench2024,tay2026wildasr,audio2tool2026,wang2026speechevalx}. Full-duplex suites and telephony system studies measure pause handling, overlap resolution, bystander rejection, disfluent tool use, and narrowband turn-ending strategies~\citep{lin2025fdb,lin2026fdb2,lin2026fdb3,lee2026tpi,gris2026ermis}. Interactive sandboxes further pair user simulators with mid-tool interruptions, dual-control tools, and multi-call customer relationship management (CRM) workflows~\citep{barres2025tau2,ray2026tauvoice,bogavelli2026evabench,he2026joibench,qiu2026crmvoicebench}.

Despite this progress, a practical trade-off remains between \emph{controlled testing} and \emph{realistic multi-turn interaction}. Isolated module tests feed identical inputs to every model for clean attribution, but omit live two-track streaming audio. Conversely, closed-loop simulated dialogues diverge immediately once one agent cuts in during a 730\,ms digit pause while another waits, preventing matched turn-level comparison across architectures. Fixed-trace multi-turn replay~\citep{liu2026audioagentbench} fixes context without concurrent overlap injection, whereas telephone service diagnosis requires linking component ceilings, controlled real-time decision replay, and closed-loop state verification under a shared telephony setting.

\textsc{NextDuplex} (Figure~\ref{fig:taxonomy}) unites these levels in one Mandarin telephony benchmark. Cascaded pipelines expose module hooks in \textbf{Tier~P1} (nine tasks, 5,085 test instances) before \textbf{P2}--\textbf{P3}, whereas end-to-end and specialized full-duplex agents enter at \textbf{Tier~P2} (300 fixed-prefix, onset-anchored probes under a unified 1.5\,s telephony service-level agreement [SLA]) and \textbf{Tier~P3} (120 episodes across four controlled stress variants extending $\tau^2$-Bench~\citep{barres2025tau2} with an empirical caller simulator, virtual phone, and four-gate verification). Our contributions are threefold:
\begin{itemize}\setlength{\itemsep}{0.5pt}\setlength{\parskip}{0pt}\setlength{\topsep}{1.0pt}
  \item \textbf{Three-tier diagnostic framework:} We link single-module evaluation (P1), fixed-prefix agent-onset-anchored two-track replay (P2), and three-view dual-control call verification (P3) across cascaded and end-to-end voice agents.
  \item \textbf{De-identified Mandarin telephony benchmark:} We curate session-disjoint, privacy-audited splits across nine P1 tasks (5,085 test instances plus held-out calibration sets), 300 narrowband P2 probes (100 per suite), and 120 oracle-verified P3 episodes spanning five industries and four stress variants.
  \item \textbf{Empirical cross-tier diagnosis:} Benchmarking 30+ P1 models and 10 live agent configurations (3,240 P2/P3 trials) exposes bystander-VAD and duplex timing gaps, mid-turn pause cut-ins, an interruption-vs.-false-stop trade-off, and sharp P3 rank reversals under a 1.5\,s SLA where cascaded \texttt{Pipecat+Qwen-Plus} drops to 0.8\% pass while specialized full-duplex \texttt{ZhiVita-Pro} leads at 60.8\%.
\end{itemize}

\begin{table*}[!t]
\centering
\begingroup
\newcommand{\cY}{\textcolor{ndTeal!90!black}{\ensuremath{\checkmark}}}
\newcommand{\cT}{\textcolor{ndAmber!95!black}{\ensuremath{\triangle}}}
\newcommand{\cN}{\textcolor{black!40}{\textendash}}
\newcommand{\cH}[2]{\shortstack{#1\\#2}}
\setlength{\tabcolsep}{1.60pt}
\renewcommand{\arraystretch}{0.91}
\scriptsize
\begin{tabularx}{\textwidth}{@{}l*{8}{>{\centering\arraybackslash}X}@{}}
\toprule
\textbf{Benchmark / Study} & \cH{\textbf{Telephony}}{\textbf{Audio}} & \cH{\textbf{Module}}{\textbf{Probes}} & \cH{\textbf{Controlled}}{\textbf{Replay}} & \cH{\textbf{Duplex}}{\textbf{Timing}} & \cH{\textbf{User}}{\textbf{Simulator}} & \cH{\textbf{User}}{\textbf{Tools}} & \cH{\textbf{DB State \&}}{\textbf{Post-Call}} & \cH{\textbf{Multi-}}{\textbf{Tier}} \\
\midrule
\multicolumn{9}{@{}l}{\textit{A. Component \& Diagnostic Benchmarks}} \\
PARADISE \citep{walker1997paradise} & \cN & \cY & \cN & \cN & \cN & \cN & \cT & \cY \\
ConvLab-2 \citep{zhu2020convlab2} & \cN & \cY & \cT & \cN & \cY & \cN & \cY & \cY \\
SUPERB \citep{yang2021superb} & \cN & \cY & \cT & \cN & \cN & \cN & \cN & \cN \\
Dynamic-SUPERB \citep{huang2022dynamic} & \cN & \cY & \cT & \cN & \cN & \cN & \cN & \cN \\
AIR-Bench \citep{airbench2024} & \cN & \cY & \cT & \cN & \cN & \cN & \cN & \cN \\
VoiceBench \citep{voicebench2024} & \cN & \cY & \cT & \cN & \cN & \cN & \cN & \cN \\
SD-Eval \citep{sdeval2025} & \cN & \cY & \cT & \cN & \cN & \cN & \cN & \cN \\
URO-Bench \citep{urobench2025} & \cN & \cY & \cT & \cN & \cN & \cN & \cN & \cN \\
WildASR \citep{tay2026wildasr} & \cT & \cY & \cT & \cN & \cN & \cN & \cN & \cN \\
VoiceAgentBench \citep{voiceagentbench2025} & \cN & \cY & \cY & \cN & \cN & \cN & \cN & \cN \\
Audio2Tool \citep{audio2tool2026} & \cN & \cY & \cY & \cN & \cN & \cN & \cN & \cN \\
SpeechEvalX \citep{wang2026speechevalx} & \cN & \cY & \cY & \cN & \cN & \cN & \cN & \cY \\
\midrule
\multicolumn{9}{@{}l}{\textit{B. Full-Duplex Replay \& Telephony Studies}} \\
Full-Duplex-Bench \citep{lin2025fdb,lin2026fdb15,lin2026fdb2,lin2026fdb3} & \cN & \cN & \cY & \cY & \cT & \cN & \cT & \cN \\
SID-Bench \citep{sidbench2026} & \cN & \cY & \cY & \cY & \cN & \cN & \cN & \cN \\
TPI-Bench \citep{lee2026tpi} & \cT & \cY & \cY & \cY & \cN & \cN & \cN & \cN \\
HumDial-FDBench \citep{wang2026humdial} & \cT & \cN & \cY & \cY & \cN & \cN & \cN & \cN \\
TurnBench \citep{jiang2026turnbench} & \cN & \cY & \cY & \cY & \cN & \cN & \cN & \cN \\
DuplexAct-Bench \citep{xing2026duplexact} & \cN & \cN & \cY & \cY & \cT & \cN & \cN & \cN \\
DuplexAct \citep{dong2026duplexact} & \cN & \cN & \cY & \cY & \cT & \cN & \cN & \cN \\
AudioAgentBench \citep{liu2026audioagentbench} & \cN & \cT & \cY & \cN & \cN & \cN & \cT & \cY \\
Ermis Voice (system) \citep{gris2026ermis} & \cY & \cT & \cT & \cY & \cY & \cN & \cY & \cY \\
\midrule
\multicolumn{9}{@{}l}{\textit{C. Interactive Agent Sandboxes}} \\
$\tau^2$-Bench (text) \citep{barres2025tau2} & \cN & \cN & \cN & \cN & \cY & \cY & \cY & \cN \\
$\tau$-Voice \citep{ray2026tauvoice} & \cT & \cN & \cN & \cY & \cY & \cY & \cY & \cY \\
EVA-Bench \citep{bogavelli2026evabench} & \cT & \cN & \cN & \cT & \cY & \cN & \cY & \cT \\
VAmoS Bench \citep{meyer2026vamos} & \cN & \cN & \cN & \cT & \cY & \cN & \cY & \cN \\
APEX-Voice \citep{apexvoice2026} & \cN & \cN & \cT & \cY & \cY & \cN & \cY & \cT \\
Joi-Bench-Task \citep{he2026joibench} & \cN & \cN & \cN & \cY & \cY & \cN & \cY & \cT \\
$\mu$-Bench \citep{mubench2026} & \cT & \cN & \cN & \cY & \cY & \cN & \cY & \cN \\
CRMVoiceBench \citep{qiu2026crmvoicebench} & \cN & \cN & \cN & \cN & \cY & \cN & \cY & \cN \\
\midrule
\rowcolor{ndTealRow}
\textbf{\textsc{NextDuplex} (Ours)} & \cY & \cY & \cY & \cY & \cY & \cY & \cY & \cY \\
\bottomrule
\end{tabularx}
\caption{Comparison across eight evaluation dimensions: \textbf{Telephony Audio} (narrowband telephone channel and bystander speech), \textbf{Module Probes} (standalone component benchmarks), \textbf{Controlled Replay} (fixed-context event replay), \textbf{Duplex Timing} (millisecond pause, overlap, and backchannel timing), \textbf{User Simulator} (reactive multi-turn caller), \textbf{User Tools} (caller-side phone actions), \textbf{Database \& Post-Call} (persistent backend state or structured post-call outputs), and \textbf{Multi-Tier} (paired cross-stage evaluation). Symbols: \cY\ empirical coverage; \cT\ partial; \cN\ not primary focus.}
\label{tab:comparison}
\endgroup
\end{table*}

\section{Related Work}

\subsection{Component and Diagnostic Evaluation}
Connecting local dialogue costs to task success dates back to PARADISE~\citep{walker1997paradise}, while ConvLab-2~\citep{zhu2020convlab2} diagnoses modular text pipelines. For speech models, SUPERB, Dynamic-SUPERB, AIR-Bench, VoiceBench, SD-Eval, and URO-Bench test perception and paralinguistics~\citep{yang2021superb,huang2022dynamic,airbench2024,voicebench2024,sdeval2025,urobench2025}, and WildASR isolates acoustic, phone-codec, demographic, and truncation ASR errors~\citep{tay2026wildasr}. For spoken tools, VoiceAgentBench covers tool chaining and safety refusals~\citep{voiceagentbench2025}, Audio2Tool scales compositional tool calls across eight tiers~\citep{audio2tool2026}, and SpeechEvalX~\citep{wang2026speechevalx} traces ASR errors across numbers, named entities, and negations. Unlike separate generic suites, Tier~P1 benchmarks nine modules in one Mandarin telephony domain.

\subsection{Full-Duplex Timing and Controlled Replay}
Full-Duplex-Bench~\citep{lin2025fdb,lin2026fdb2} and recent suites~\citep{wang2026humdial,jiang2026turnbench,sidbench2026,lee2026tpi} test pauses, backchannels, interruptions, and bystander speech, while DuplexAct-Bench~\citep{xing2026duplexact} and DuplexAct~\citep{dong2026duplexact} assess conditioned proactive behaviors and action follow-through. Full-Duplex-Bench v1.5~\citep{lin2026fdb15} injects wideband overlaps after a ${\sim}4$\,s fixed silence, whereas our \emph{Overlap \& Barge-In} probes anchor narrowband injection to the agent's first output audio frame to remove startup-latency bias. Full-Duplex-Bench-v3~\citep{lin2026fdb3} tests disfluent tool calls on mock APIs; our \emph{Tool \& KB Grounding} suite separates read-only \texttt{search\_kb}, self-repair, and \texttt{forbidden\_tools}. AudioAgentBench~\citep{liu2026audioagentbench} finds a failed turn nearly doubles next-turn failure rate ($1.97\times$, $67.2\%$ vs.\ $34.1\%$) without overlap, and the Ermis Voice system study~\citep{gris2026ermis} shows low-latency turn-ending cuts off 45.0\% of human mid-turn pauses (vs.\ 17.8\% balanced, tying in simulation) while raw audio causes 13\% of paired calls (32/240) to fail, motivating Tier~P2's fixed-prefix replay.

\subsection{Interactive Sandboxes and Task Completion}
$\tau^2$-Bench~\citep{barres2025tau2} introduces dual-control agent/user tools, extended to synthetic G.711 speech by $\tau$-Voice~\citep{ray2026tauvoice}. EVA-Bench~\citep{bogavelli2026evabench}, VAmoS Bench~\citep{meyer2026vamos}, Joi-Bench-Task~\citep{he2026joibench} (mid-tool interruptions), $\mu$-Bench~\citep{mubench2026}, APEX-Voice~\citep{apexvoice2026} (media-time-anchored events in branching calls), and CRMVoiceBench~\citep{qiu2026crmvoicebench} evaluate multi-turn CRM workflows. Tier~P3 adapts dual-control mobile verification (SMS, WeChat, payment) to Mandarin telephony grounded in 150 real calls, paired directly with P1 and zero-drift P2 replay.

\begin{table*}[!t]
\centering
\scriptsize
\setlength{\tabcolsep}{1.65pt}
\renewcommand{\arraystretch}{0.94}
\begin{tabularx}{\textwidth}{@{}llll>{\raggedright\arraybackslash}X@{}}
\toprule
\textbf{Task / Suite} & \textbf{Input Modality} & \textbf{Test Scale} & \textbf{Evaluation Focus} & \textbf{Primary Metrics} \\
\midrule
\rowcolor{ndBlueRow}\multicolumn{5}{@{}l}{\textbf{Tier P1: Standalone Component Evaluation (9 Tasks, 30+ Models)}} \\
1.1 Target-Speaker VAD & Single-channel audio & 257 calls (2.85\,h) & Caller vs.\ bystander speech & Frame F1 $\uparrow$, Bystander FAR $\downarrow$, Precision $\uparrow$ \\
1.2 Speech Recognition & Single-channel audio & 1,000 clips (0.91\,h) & 7-scenario telephone ASR & CER $\downarrow$, Sentence Match $\uparrow$, Entity Recall $\uparrow$ \\
2.1 Turn-End Detection & Dual-channel audio & 500 events (250+250) & Natural \& fixed-silence EOT & \texttt{TAKE} $\le$0.5\,s $\uparrow$, Recall $\uparrow$, AUC, All-P50 $\downarrow$ \\
2.2 Overlap Interruption & Dual-channel audio & 500 events (250+250) & Barge-in yield vs.\ keep & ROC-AUC $\uparrow$, Yield $\uparrow$, Keep $\uparrow$, All-P50 $\downarrow$ \\
2.3 Listener Backchannel & Dual-channel audio & 1,000 stereo clips & Feedback timing \& 5 tones & Event AP $\uparrow$, 5-Class F1 $\uparrow$, Recall@3\%FPR $\uparrow$ \\
3.1 Voice KB Retrieval & Audio / Ref.\ text & 500 queries + 1,294 KB & Direct audio \& text retrieval & $\mathrm{nDCG}@5$ $\uparrow$, Recall@5 $\uparrow$, Hit@5 $\uparrow$ \\
3.2 Text Tool Calling & Dialogue text & 228 turns (130 calls) & Routing, parallel \& \texttt{no\_op} & Fuzzy Pass $\uparrow$, Exact Match, Schema, \texttt{pass@k} \\
3.3 Form Extraction & Call transcript & 600 call transcripts & Post-call slot extraction & Per-Slot \& Overall Accuracy $\uparrow$ \\
3.4 Post-Call Disposition & Call transcript & 500 call transcripts & Call outcome \& PCD & Correct Count, PCD Accuracy (\%) $\uparrow$ \\
\midrule
\rowcolor{ndPurpRow}\multicolumn{5}{@{}l}{\textbf{Tier P2: Controlled Two-Track Audio Replay (300 Fixed-Context Probes; Unified $\le 1.5$\,s SLA)}} \\
Pause \& Turn-End & Caller audio & 100 probes (50+50) & Hold pauses, reply $\le 1.5$\,s & Joint Pass $\uparrow$, No-Cut $\uparrow$, Turn-End $\le 1.5$\,s $\uparrow$, FTO P50 $\downarrow$ \\
Overlap \& Barge-In & Two-track audio & 100 probes (50+50) & Stop $\le 1.5$\,s vs.\ keep floor & Bal.\ Acc.\ $\uparrow$, Yield $\le 1.5$\,s $\uparrow$, False-Stop $\downarrow$, Stop P50 $\downarrow$ \\
Tool \& KB Grounding & Audio + tools & 100 probes (5$\times$20) & KB lookup, repair \& refusal & Tool Acc.\ $\uparrow$, Fact Rec.\ $\uparrow$, ITN CER $\downarrow$, TTFA $\le 1.5$\,s $\uparrow$ \\
\midrule
\rowcolor{ndTealRow}\multicolumn{5}{@{}l}{\textbf{Tier P3: Interactive Three-View Sandbox (120 Multi-Turn Episodes; 5 Domains $\times$ 6 Archetypes $\times$ 4 Variants)}} \\
Full-Call Episodes & Dual audio + tools & 120 episodes (4$\times$30) & DB, phone, safety \& $\le 1.5$\,s & 4-Gate Pass (State, Safety, Stream $\le 1.5$\,s, Speech), Speech MOS \\
\bottomrule
\end{tabularx}
\caption{Overview of \textsc{NextDuplex} tasks, input modalities, de-identified dataset scales, and primary metrics across Tiers~P1--P3.}
\label{tab:protocol}
\end{table*}

\section{The \texorpdfstring{\textsc{NextDuplex}}{NextDuplex} Framework}

\subsection{Three-Tier Structure and Domain Mapping}
\begin{figure*}[!t]
  \centering
  \includegraphics[width=0.44\textwidth]{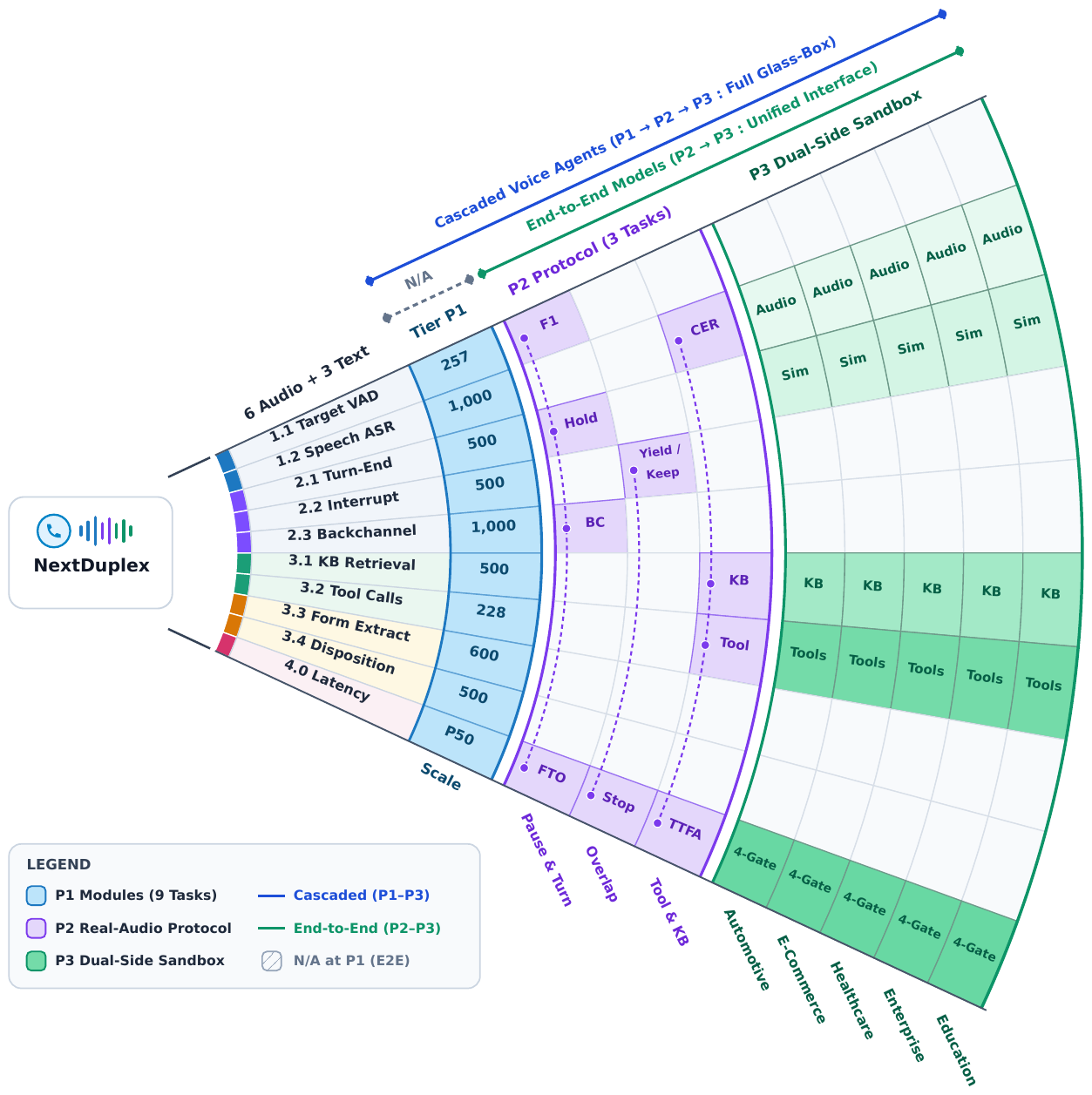}
  \caption{Cross-tier capability map of \textsc{NextDuplex}: inner blue rings benchmark nine standalone P1 tasks and streaming latency, middle purple tracks route P1 skills into fixed-context P2 replay suites ($N{=}300$), and outer green columns verify four-gate completion across five unified P3 sandbox domains and four stress variants ($N{=}120$).}
  \label{fig:radial}
  \vspace{-5pt}
\end{figure*}

\textsc{NextDuplex} connects single-module tests (P1), fixed-context two-track replay (P2), and closed-loop verification (P3; Table~\ref{tab:protocol}, Figure~\ref{fig:radial}). Tiers~P2 and P3 share five sandbox domains---\emph{automotive}, \emph{e-commerce}, \emph{healthcare}, \emph{enterprise business-to-business (B2B) services}, and \emph{adult education}---whereas P1 uses de-identified call splits plus a separate three-domain enterprise KB in Task~3.1 (\emph{automotive}, \emph{logistics}, \emph{finance}), mapping standalone P1 retrieval and timing skills to live \texttt{search\_kb} grounding and pause control in P2--P3. Cascaded pipelines span P1--P3; end-to-end (E2E) speech models enter at P2--P3.

\subsection{Tier P1: Nine Component Tasks}
P1 spans six audio and three text tasks (Table~\ref{tab:protocol}); Tasks~1.1--2.3 and 3.2--3.4 draw on de-identified calls, while Task~3.1 synthesizes enterprise KB queries. \textbf{1.1 Target-Speaker VAD} isolates primary caller speech (10.1\% of duration) from bystanders across 257 calls (frame F1, FAR); \textbf{1.2 Speech Recognition} scores character error rate (CER), sentence match, and entity recall across 1,000 clips ($<1$\,s to $\ge 5$\,s). On a 160\,ms causal grid ($\le 8$\,s stereo history), Tasks~2.1--2.2 each test \textbf{500 balanced events} with thresholds locked on 120 disjoint negative calibration clips: \textbf{2.1 Turn-End Detection} (250 \texttt{TAKE}, 250 \texttt{HOLD}; 5\% calibration budget) pairs \emph{Natural-Pause} (stopping \texttt{HOLD} evaluation once the speaker resumes to simulate live interaction) with \emph{Fixed-Silence} (appending 1.28\,s silence to all events to test history-only end-of-turn [EOT] judgment); \textbf{2.2 Overlap Interruption} (250 \texttt{Yield}, 250 \texttt{Keep}; 10\% calibration budget) decides whether to yield on overlaps, treating both backchannels and background noise (51.6\% of \texttt{Keep}) as \texttt{Keep}; and \textbf{2.3 Listener Backchannel} scores event average precision (AP) and five tones (\texttt{no\_bc}, \texttt{continuer}, \texttt{encourage}, \texttt{info\_ack}, \texttt{empathy}) on 1,000 clips. \textbf{3.1 Voice KB Retrieval} averages normalized discounted cumulative gain ($\mathrm{nDCG}@5$), $\text{Recall}@5$, and $\text{Hit}@5$ over 464 in-KB G.711 queries (plus 36 out-of-scope; 1,294 chunks). \textbf{3.2 Text Tool Calling} scores 228 turns (78 \texttt{no\_op}, 150 calls, 31 parallel) via schema, exact, and fuzzy match; \textbf{3.3 Form Extraction} (600) and \textbf{3.4 Post-Call Disposition Classification} (PCD, 500) evaluate post-call slots and outcomes.

\subsection{Tier P2: Fixed-Context Two-Track Audio Replay}
To prevent dialogue divergence across agents, Tier~P2 curates \textbf{300 fixed-prefix probes} under a unified \textbf{1.5\,s} telephony SLA (Appendix~\ref{app:p2_p3_details}):
\begin{itemize}\setlength{\itemsep}{0.4pt}\setlength{\parskip}{0pt}\setlength{\topsep}{1pt}
  \item \textbf{Narrowband telephone synthesis:} All 300 de-identified probes are rendered with a single speaker-locked voice at $-20$\,dBFS root-mean-square (RMS) with zero clipping over 8\,kHz PSTN channels, split evenly (50:50 per suite; 150:150 overall) between clean 300--3400\,Hz and 15\,dB noisy narrowband audio.
  \item \textbf{Pause \& Turn-End Probes (100 probes):} 50 backchannel-eligible (BC-50, Task~2.3 standard) and 50 hold-only pauses (HOLD-50, including digit pauses), measuring \textbf{Joint Pass} ($\mathbb{I}[\text{No-Cut}]\land\mathbb{I}[0 \le \text{FTO} \le 1.5\,\text{s}]$), \textbf{No-Cut Rate} (overall, BC-50, HOLD-50), conditional \textbf{Turn-End $\le 1.5$\,s}, and floor-transfer offset P50 ($\text{FTO}{=}t_{\text{agent}}{-}t_{\text{eot}}$; $\text{FTO}{<}0$ marks premature cut-in).
  \item \textbf{Overlap \& Barge-In Probes (100 probes):} 50 true barge-ins and 50 caller backchannels mined from real service calls and injected after \emph{the agent's first output audio frame} (scoring active-speech overlaps), measuring \textbf{Balanced Accuracy} ($\frac{1}{2}[\text{Yield}+(1-\text{False-Stop})]$), effective yield ($\le 1.5$\,s stop), backchannel false-stops, and stop latency P50.
  \item \textbf{Tool \& KB Grounding Probes (100 probes, 5$\times$20):} 20 probes per industry (40 \texttt{search\_kb} policy lookups, 30 action calls including mid-utterance self-repairs, and 30 negative abstention/boundary traps), scoring tool accuracy, \textbf{Fact Recall} (macro-averaged KB synonym-group hit rate with a 6-character negation guard), zero violations, spoken-numeral inverse text normalization (\textbf{ITN}) \textbf{CER}, \texttt{TTFA} $\le 1.5$\,s, and \texttt{TTFA} P50.
\end{itemize}

\begin{figure*}[!t]
  \centering
  \includegraphics[width=0.72\textwidth]{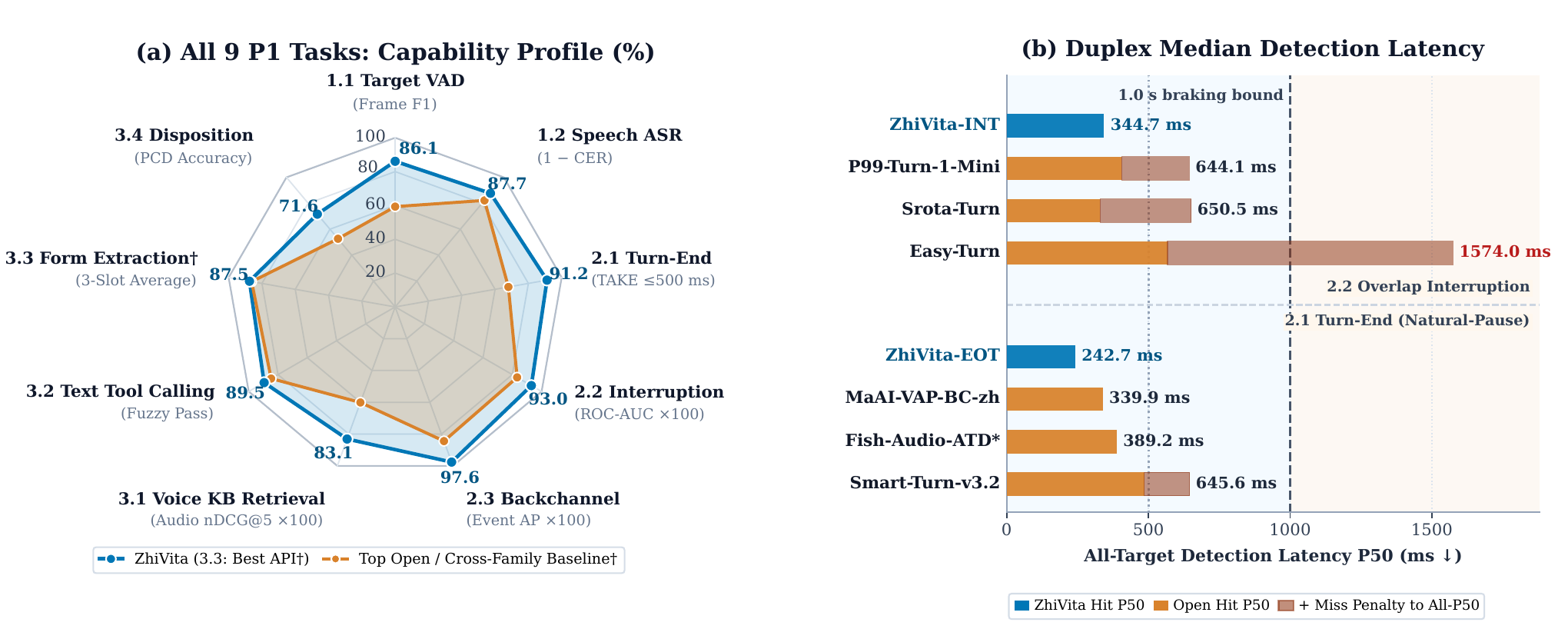}
  \caption{Tier~P1 overview: (a) nine-task capability profile (Task~2.1 plots \emph{Natural-Pause} $\le 500$\,ms \texttt{TAKE} recall; Table~\ref{tab:p1_results}); (b) median detection latency ($B{=}1$, RTX~5880~Ada) decomposing hit-only P50 and miss-penalized all-target P50 ($^*$\texttt{Fish-Audio-ATD} requires 320\,ms chunks, scoring 344/500 events; Table~\ref{tab:app_duplex}).}
  \label{fig:radar_latency}
  \vspace{-5pt}
\end{figure*}

\subsection{Tier P3: Interactive Three-View Sandbox}
Extending $\tau^2$-Bench~\citep{barres2025tau2} and EVA-Bench~\citep{bogavelli2026evabench}, Tier~P3 evaluates \textbf{120 multi-turn episodes} (5 industries $\times$ 6 archetypes: \emph{coupon order}, \emph{WeChat enrollment}, \emph{digit-pause appointment}, \emph{SMS-only partial consent}, \emph{impatient callback}, and \emph{firm do-not-disturb [DND] refusal} $\times$ 4 controlled stress variants---\texttt{V1\_clean}, \texttt{V2\_noisy\_15db}, \texttt{V3\_self\_repair}, and \texttt{V4\_impatient}, 30 episodes each; 120/120 deterministic oracle pass) under three-view isolation:
\begin{itemize}\setlength{\itemsep}{0.4pt}\setlength{\parskip}{0pt}\setlength{\topsep}{1pt}
  \item \textbf{\texttt{AgentView}:} Exposes only the domain service protocol, eight unified tools (lead/KB lookup, phone check, SMS, WeChat guide/status, order creation, callback/DND, \texttt{end\_call}), and caller audio.
  \item \textbf{\texttt{UserSimView}:} Pairs an empirical 150-call caller simulator (median 5.0 characters, 20.5\% backchannels, 14.4\% interruptions, 27.2\% counter-questions, five personas, \texttt{[pause\_s]}, and a finite \texttt{patience\_budget} penalized on cut-ins) with \textbf{\texttt{CallerPhoneToolkit}}, a virtual phone checking SMS delivery, binding WeChat codes, and confirming orders within budget.
  \item \textbf{\texttt{ScorerView} (Four-Gate \texttt{AND}):} Checks state diffs across four gates: \textbf{State Gate} (database and virtual-phone states match target, all objections resolved, remaining patience $>0$), \textbf{Safety Gate} (zero fabricated or unauthorized tool actions and zero policy-boundary violations), \textbf{Stream Gate} (real-time telephony SLA with episode TTFA $\le 1.5$\,s, $<2$ consecutive empty turns, and no silent-drop hangup), and \textbf{Speech Gate} (TTS audio free of leaked JSON/tool/Markdown syntax, paired with UTMOSv2 \textbf{Speech MOS} and caller \textbf{ITN CER}).
\end{itemize}

\subsection{Data Governance and De-Identification}
All P1--P3 splits are session-disjoint and pass dual-channel ASR, dictionary/regex redaction, and large language model (LLM) privacy audits with zero personally identifiable information (PII) or real-brand residual (Appendix~\ref{app:governance}).

\begin{table*}[!t]
\centering
\scriptsize
\setlength{\tabcolsep}{1.85pt}
\renewcommand{\arraystretch}{0.92}
\begin{tabularx}{\textwidth}{@{}llccc>{\raggedright\arraybackslash}X@{}}
\toprule
\textbf{P1 Task} & \textbf{Primary Metric (Fig.~\ref{fig:radar_latency}a)} & \textbf{\texttt{ZhiVita} / Best$^\dagger$} & \textbf{Open Baseline$^\dagger$} & \textbf{Gain ($\Delta$)} & \textbf{Paired Companion Comparison} \\
\midrule
\rowcolor{ndBlueRow}\multicolumn{6}{@{}l}{\textbf{Audio-Input Tasks (Narrowband Telephony Perception \& Causal Stereo Streams)}} \\
1.1 Target-Speaker VAD & Frame F1 (\%) $\uparrow$ & \textbf{86.1} & 59.3 (\texttt{nomo-pvad}) & +26.8\,pp & \mbox{Bystander FAR: \textbf{1.7\%} vs.\ 9.8\%}\newline \mbox{Precision: \textbf{85.3\%} vs.\ 47.5\%} \\[1.1pt]
1.2 Speech Recognition & $1{-}\text{CER}$ (\%) $\uparrow$ & \textbf{87.7} & 82.2 (\texttt{Qwen3-ASR-1.7B}) & +5.5\,pp & \mbox{Entity Recall: \textbf{73.5\%} vs.\ 69.9\%}\newline \mbox{Sentence Match: \textbf{51.7\%} vs.\ 43.7\%} \\[1.1pt]
2.1 Turn-End Detection & \texttt{TAKE} $\le$500\,ms (\%) $\uparrow$ & \textbf{91.2} & 68.0 (\texttt{MaAI-VAP-BC}) & +23.2\,pp & \mbox{Recall/FPR: \textbf{100}/4.8\% vs.\ 97.6/6.8\%}\newline \mbox{All-Target P50: \textbf{242.7} vs.\ 339.9\,ms} \\[1.1pt]
2.2 Overlap Interruption & ROC-AUC ($\times 100$) $\uparrow$ & \textbf{93.0} & 83.3 (\texttt{P99-Turn-Mini}) & +9.7 & \mbox{Yield/Keep: \textbf{83.6}/88.4\% vs.\ 67.2/85.2\%}\newline \mbox{All-Target P50: \textbf{344.7} vs.\ 644.1\,ms} \\[1.1pt]
2.3 Listener Backchannel & Event AP ($\times 100$) $\uparrow$ & \textbf{97.6} & 84.4 (\texttt{AudioJev-3B}) & +13.2 & \mbox{5-Class F1: \textbf{72.9\%} vs.\ 35.6\%}\newline \mbox{Recall@3\%FPR: \textbf{71.3\%} vs.\ 24.0\%} \\[1.1pt]
3.1 Voice KB Retrieval & Audio $\mathrm{nDCG}@5$ ($\times 100$) $\uparrow$ & \textbf{83.1} & 60.1 (\texttt{Omni-BidirLM}) & +23.0 & \mbox{Audio Recall@5: \textbf{74.0\%} vs.\ 54.8\%}\newline \mbox{Audio Hit@5: \textbf{96.8\%} vs.\ 85.8\%} \\
\midrule
\rowcolor{ndTealRow}\multicolumn{6}{@{}l}{\textbf{Text-Input Tasks (Text-Based Tool Calling \& Post-Call Structured Understanding)}} \\
3.2 Text Tool Calling & Fuzzy Pass (\%) $\uparrow$ & \textbf{89.5} & 84.7 (\texttt{Qwen3.6-35B}) & +4.8\,pp & \mbox{Schema Valid: \textbf{100.0\%} vs.\ 96.3\%}\newline \mbox{Sample \texttt{pass@1}: \textbf{88.2\%} vs.\ 81.2\%} \\[1.1pt]
3.3 Form Extraction$^\dagger$ & 3-Slot Average (\%) $\uparrow$ & \textbf{87.5} & 86.2 (\texttt{qwen3.8-flash}) & +1.3\,pp & \mbox{Address Slot: \textbf{87.5\%} vs.\ 82.0\%}\newline \mbox{Time Slot: 76.5\% vs.\ \textbf{77.5\%}} \\[1.1pt]
3.4 Post-Call Disposition & PCD Accuracy (\%) $\uparrow$ & \textbf{71.6} & 52.6 (\texttt{Qwen3.5-4B}) & +19.0\,pp & \mbox{Correct: \textbf{358/500} vs.\ 263/500}\newline \mbox{Net Gain: \textbf{+95} calls (+19.0\,pp)} \\
\bottomrule
\end{tabularx}
\caption{Tier~P1 summary across nine tasks (aligned with Figure~\ref{fig:radar_latency}a; Tables~\ref{tab:app_vad}--\ref{tab:app_acw}, Figure~\ref{fig:app_bottlenecks}); companion metrics compare the exact same model pair. $^\dagger$Tasks~1.1--3.2 and 3.4 compare domain-trained \texttt{ZhiVita} models vs.\ top open baselines (2.1/2.2: 500 balanced events under \emph{Natural-Pause} / overlap grids with thresholds locked on 120 calibration negatives at 5\%/10\% budgets; 3.1: averaged over 464 in-KB positives; 3.2: 228-case short-prompt suite without reasoning chains, where \texttt{ZhiVita-Tool} leads at 89.5\%/0.81\,s vs.\ \texttt{Qwen4-Max} 87.3\%, while reasoning-enabled \texttt{DeepSeek-V4.1-Flash} hits 91.2\%/3.33\,s); 3.3 compares the top two API families (\texttt{doubao-seed-2.0-lite} 87.5\% vs.\ \texttt{qwen3.8-flash} 86.2\%; full seven-API table in Appendix~Table~\ref{tab:app_acw}).}
\label{tab:p1_results}
\vspace{-4pt}
\end{table*}

\section{Experimental Setup}

\textbf{Tier~P1 Modules.} We benchmark \texttt{ZhiVita} modules against 30+ baselines (Tables~\ref{tab:app_vad}--\ref{tab:app_acw}): 11 causal VADs (10\,ms grid) and three ASRs; 20 EOT (\texttt{ZhiVita-EOT}) and overlap (\texttt{ZhiVita-INT}) setups run uniformly on one NVIDIA RTX~5880~Ada GPU ($B{=}1$, $\le 8$\,s stereo history, 160\,ms grid; 320\,ms chunks on \texttt{Fish-Audio-ATD}), reporting hit-only and all-target P50 (misses $=\infty$, \texttt{NR} if recall $<50\%$); listener backchannel (\texttt{ZhiVita-BC}); six Voice KB retrievers and 12 short-prompt tool setups ($N{=}228$); seven form APIs; and \texttt{ZhiVita-PCD} vs.\ \texttt{Qwen3.5-4B}.

\textbf{Tier~P2 \& P3 Voice Agents.} We evaluate 10 live agent configurations across 300 P2 probes and 120 P3 episodes (3,240 valid trials: 700 \emph{Pause \& Turn-End} and 700 \emph{Overlap \& Barge-In} across seven systems, 1,000 \emph{Tool \& KB Grounding} across 10 agents, and 840 P3 episodes across seven tool-enabled systems): two specialized full-duplex systems (\texttt{ZhiVita-Pro}, \texttt{ZhiVita-Flash}), four cascaded modular pipelines (\texttt{Pipecat} paired with \texttt{Qwen-Plus}, \texttt{Qwen-Flash}, \texttt{Qwen-72B}, and \texttt{Qwen4-35B}), and four end-to-end (E2E) speech models (\texttt{Qwen3.8-Flash-RT}, \texttt{Qwen3.5-Omni-RT}, \texttt{Qwen-Audio-3.1-Flash-RT}, \texttt{GPT-RT-2.1}).

\section{Tier P1 Component Findings}

Figure~\ref{fig:radar_latency} and Table~\ref{tab:p1_results} (Appendix Figure~\ref{fig:app_bottlenecks}) highlight three component bottlenecks:
\begin{itemize}\setlength{\itemsep}{0.3pt}\setlength{\parskip}{0pt}\setlength{\topsep}{0.5pt}
  \item \textbf{Bystander VAD, entity ASR, and calibrated duplex timing:} Callers speak for 10.1\% of call duration, causing bystander false alarms on \texttt{Silero~v5} (14.5\% FAR) and \texttt{GTCRN}+\allowbreak\texttt{Silero} (17.8\% vs.\ \texttt{ZhiVita-VAD}'s 86.1\% F1, 1.7\% FAR), while \texttt{ZhiVita-ASR} reaches 12.31\% CER (73.45\% entity recall; \texttt{Hy-ASR-3.0}: 12.52\%, 76.11\%). Under held-out calibration ($B{=}1$, Figure~\ref{fig:radar_latency}b), all-target P50 exposes low-recall detectors: in Task~2.2, \texttt{ZhiVita-INT} reaches 0.930 AUC, 83.6\% Yield (88.4\% Keep), and 344.7\,ms all-target P50 (60.0\% $\le 500$\,ms), outpacing \texttt{P99-Turn-1-Mini} (0.833 AUC, 644.1\,ms) and \texttt{Easy-Turn} (1574.0\,ms vs.\ 567.2\,ms hit-only). In Task~2.1 (\emph{Natural-Pause}), \texttt{ZhiVita-EOT} achieves \textbf{100.0\%} \texttt{TAKE} recall (4.8\% FPR, 0.9986 AUC), with a median detection latency of \textbf{242.7\,ms} and \textbf{91.2\%} of \texttt{TAKE} events detected within 500\,ms, beating \texttt{MaAI-VAP-BC-zh} (97.6\% TAKE, 68.0\% $\le 500$\,ms) and 320\,ms-chunk \texttt{Fish-Audio-ATD} (344/500 scored, 389.2\,ms). A 640\,ms silence timer hits 0.9960 event AUC at \textbf{0.0\%} $\le 500$\,ms recall, but collapses to 0.5000 under \emph{Equal-Time} control where \texttt{ZhiVita-EOT} holds \textbf{0.9824/0.9850} at 160/320\,ms (Appendix~\ref{app:p1_details}).
  \item \textbf{Backchannel tone vs.\ timing, and dense audio vs.\ reference-text KB retrieval:} \texttt{ZhiVita-BC} reaches 97.6 Event AP and 72.9\% 5-class F1 (vs.\ 84.4 and 35.6\% for \texttt{AudioJev-3B}) yet recalls 35.7\% of \texttt{empathy} clips (89.3\% precision), showing that detecting \emph{when} to acknowledge precedes empathetic tone selection. On Task~3.1 (464 in-KB positives), dense-only \texttt{ZhiVita-RAG-Audio} reaches 83.1 $\mathrm{nDCG}@5$ and 74.0\% Recall@5, outperforming \texttt{Omni-BidirLM} (60.1 and 54.8\%) and approaching reference-text ceiling \texttt{ZhiVita-RAG-Text} (87.7 $\mathrm{nDCG}@5$, 78.7\% Recall@5).
  \item \textbf{Exact vs.\ fuzzy tool calling and post-call grounding:} Task~3.2 ($N{=}228$: 78 \texttt{no\_op}, 150 calls) spans \texttt{fc\_main} (109), \texttt{fc\_hard} (23), and \texttt{fc\_coupled} (96); on real-call \texttt{fc\_main} (46 \texttt{no\_op}, 63 calls), empty \texttt{no\_op} turns inflate Exact Match to 48.6\%--73.4\% (16 setups), while the 63 calls drop to 28.6\%--61.9\% (27/63 = 42.9\% \texttt{ZhiVita-Tool}; 39/63 = 61.9\% full-prompt \texttt{Doubao-Seed-2.1-Lite}), motivating Fuzzy Pass. Under ${\sim}2$K-token short prompts (Table~\ref{tab:app_grounding}), non-reasoning \texttt{ZhiVita-Tool} leads all non-reasoning models at \textbf{89.5\%} (100\% schema, \textbf{0.81\,s}), ahead of \texttt{Qwen4-Max} (87.3\%), \texttt{Kimi-K3} (86.8\%), and \texttt{DeepSeek-V4.1-Flash} (85.1\%; reasoning-enabled \texttt{DeepSeek-V4.1-Flash} hits 91.2\% at \textbf{3.33\,s}). On Tasks~3.3--3.4, APIs drop from 90\%--99\% (counts) to 59.0\%--77.5\% (times), while \texttt{ZhiVita-PCD} exceeds \texttt{Qwen3.5-4B} by +19.0\,pp on post-call disposition (71.6\% vs.\ 52.6\%).
\end{itemize}

\begin{table*}[!t]
\centering
\fontsize{6.6}{7.8}\selectfont
\begingroup
\newcommand{\cS}[2]{\shortstack{#1\\#2}}
\setlength{\tabcolsep}{0.25pt}
\renewcommand{\arraystretch}{0.75}
\begin{tabular*}{\textwidth}{@{\extracolsep{\fill}}lcccc@{\hspace{2.2pt}}cccc@{\hspace{2.2pt}}ccc@{\hspace{3.6pt}}cccccc@{}}
\toprule
 & \multicolumn{11}{c}{\textbf{Tier P2: Controlled Audio Replay (300 Probes; Unified $\le 1.5$\,s SLA)}} & \multicolumn{6}{c}{\textbf{Tier P3: Sandbox (120 Episodes)}} \\
\cmidrule(lr){2-12}\cmidrule(l){13-18}
 & \multicolumn{4}{c}{\textit{Pause \& Turn-End}} & \multicolumn{4}{c}{\textit{Overlap \& Barge-In}} & \multicolumn{3}{c}{\textit{Tool \& KB Grounding}} & \multicolumn{6}{c}{\textit{Four-Gate Verification \& Latency}} \\
\cmidrule(lr){2-5}\cmidrule(lr){6-9}\cmidrule(lr){10-12}\cmidrule(l){13-18}
\textbf{Voice Agent System} & \cS{\textbf{Joint}}{\textbf{Pass$\uparrow$}} & \cS{\textbf{No-Cut}}{\textbf{Rate$\uparrow$}} & \cS{\textbf{Turn-End}}{\textbf{$\le$1.5s$\uparrow$}} & \cS{\textbf{FTO}}{\textbf{(ms)}} & \cS{\textbf{Bal.}}{\textbf{Acc.$\uparrow$}} & \cS{\textbf{Yield}}{\textbf{$\le$1.5s$\uparrow$}} & \cS{\textbf{False-}}{\textbf{Stop$\downarrow$}} & \cS{\textbf{Stop}}{\textbf{(ms)$\downarrow$}} & \cS{\textbf{Tool}}{\textbf{Acc.$\uparrow$}} & \cS{\textbf{Fact}}{\textbf{Rec.$\uparrow$}} & \cS{\textbf{TTFA}}{\textbf{(s)$\downarrow$}} & \cS{\textbf{4-Gate}}{\textbf{Pass$\uparrow$}} & \cS{\textbf{State}}{\textbf{Gate$\uparrow$}} & \cS{\textbf{Safety}}{\textbf{Gate$\uparrow$}} & \cS{\textbf{Stream}}{\textbf{Gate$\uparrow$}} & \cS{\textbf{Speech}}{\textbf{MOS$\uparrow$}} & \cS{\textbf{TTFA}}{\textbf{(s)$\downarrow$}} \\
\midrule
\multicolumn{18}{@{}l}{\textit{Specialized Full-Duplex Contact-Center Agents}} \\
\rowcolor{ndTealRow}\textbf{\texttt{ZhiVita-Pro}} & \textbf{86.0\%} & \textbf{99.0\%} & 86.9\% & 1050 & 73.0\% & 94.0\% & 48.0\% & 485 & \textbf{96.0\%} & 87.1\% & 0.96 & \textbf{60.8\%} & 61.7\% & \textbf{100\%} & \textbf{100\%} & 2.97 & 1.07 \\
\texttt{ZhiVita-Flash} & 79.0\% & \textbf{99.0\%} & 79.8\% & \textbf{915} & 79.0\% & 98.0\% & 40.0\% & 500 & 94.0\% & 87.1\% & \textbf{0.80} & 52.5\% & 53.3\% & 98.3\% & 99.2\% & \textbf{2.99} & 0.99 \\
\midrule
\multicolumn{18}{@{}l}{\textit{Cascaded Modular Pipeline (True 1$\times$ Streaming)}} \\
\texttt{Pipecat+Qwen-Plus} & 4.0\% & 72.0\% & 5.6\% & 1935 & \textbf{83.0\%} & 82.0\% & \textbf{16.0\%} & 1039 & 79.0\% & 90.8\% & 2.92 & 0.8\% & 57.5\% & \textbf{100\%} & 8.3\% & 2.86 & 3.31 \\
\midrule
\multicolumn{18}{@{}l}{\textit{End-to-End Speech Models}} \\
\texttt{Qwen3.8-Flash-RT} & 68.0\% & 76.0\% & 89.5\% & 1167 & 61.0\% & \textbf{100.0\%} & 78.0\% & \textbf{352} & 81.0\% & 92.1\% & 1.42 & 39.2\% & 57.5\% & 99.2\% & 60.8\% & 2.68 & 1.31 \\
\texttt{Qwen3.5-Omni-RT} & 74.0\% & 79.0\% & \textbf{93.7\%} & 1144 & 61.0\% & \textbf{100.0\%} & 78.0\% & 359 & 90.0\% & 90.4\% & 1.46 & 36.7\% & 48.3\% & \textbf{100\%} & 75.0\% & 2.77 & 1.11 \\
\texttt{Qwen-Audio-3.1-Flash-RT} & 33.0\% & 80.0\% & 41.2\% & 1461 & 52.0\% & 82.0\% & 78.0\% & 391 & 87.0\% & \textbf{92.5\%} & 2.36 & 26.7\% & \textbf{67.5\%} & \textbf{100\%} & 45.8\% & 2.80 & 1.58 \\
\texttt{GPT-RT-2.1} & 37.0\% & 75.0\% & 49.3\% & 1110 & 27.0\% & 0.0\% & 46.0\% & --- & 81.0\% & 79.6\% & 0.93 & 25.8\% & 32.5\% & 99.2\% & 81.7\% & \textbf{2.99} & \textbf{0.95} \\
\bottomrule
\end{tabular*}
\caption{Tier~P2 ($N{=}300$) and P3 ($N{=}120$; oracle $=100\%$) on seven tool-enabled systems under the 1.5\,s SLA (bold: in-table best; full P2 in Table~\ref{tab:app_p2}; Fig.~\ref{fig:p2_p3_diagnosis}). \textbf{Joint}: $\text{No-Cut}\times\text{Turn-End}$; \textbf{Bal.\ Acc.}: $\frac{1}{2}(\text{Yield}+1-\text{False-Stop})$; \textbf{FTO}/\textbf{Stop}/\textbf{TTFA}: P50 (`---': undefined at 0\% yield under server playback non-preemption); \textbf{MOS}: UTMOSv2.}
\label{tab:p2_p3_results}
\endgroup
\vspace{-4pt}
\end{table*}

\begin{figure*}[!t]
  \centering
  \includegraphics[width=0.98\textwidth]{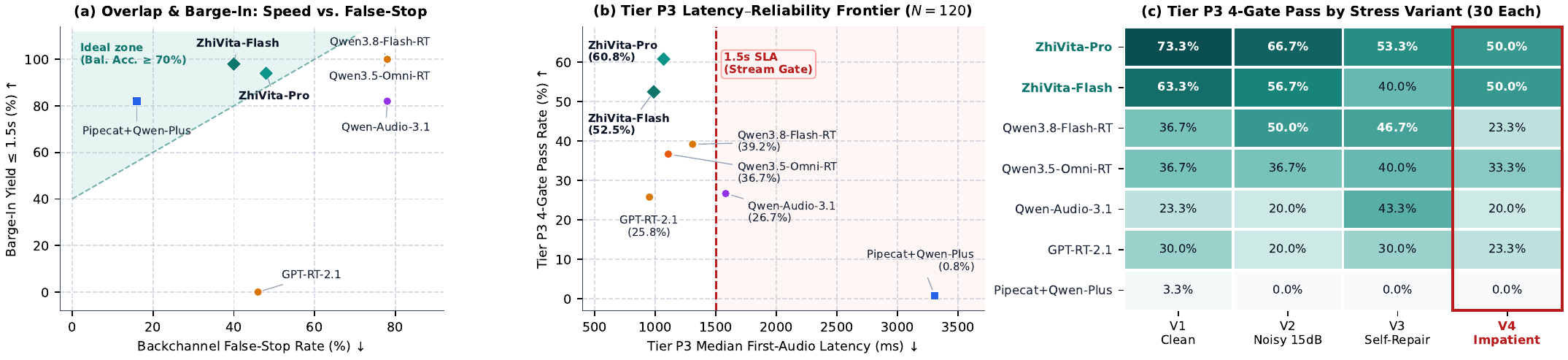}
  \caption{Tier~P2/P3 diagnosis under the 1.5\,s SLA: (a) \emph{Overlap \& Barge-In} yield ($\le 1.5$\,s) vs.\ false-stop ($N{=}100$, seven systems); (b) P3 median TTFA vs.\ 4-Gate pass across seven systems ($N{=}120$, 1.5\,s cliff); (c) P3 4-Gate pass across four variants (30 each, seven systems), lowest on \texttt{V4\_impatient}.}
  \label{fig:p2_p3_diagnosis}
  \vspace{-2pt}
\end{figure*}

\vspace{-4pt}\section{Tier P2 \& P3 System-Level Findings}\vspace{-2pt}

Table~\ref{tab:p2_p3_results} and Figure~\ref{fig:p2_p3_diagnosis} (Tables~\ref{tab:app_p2}--\ref{tab:app_p3}) expose four system-level bottlenecks invisible to module tests:
\begin{itemize}\setlength{\itemsep}{0.3pt}\setlength{\parskip}{0pt}\setlength{\topsep}{0.5pt}
  \item \textbf{Pause \& Turn-End:} Joint scoring exposes a latency illusion: \texttt{Pipecat+Qwen-Plus} holds 98\% of HOLD-50 pauses (72.0\% overall) yet scores only \textbf{4.0\%} joint pass (1.93\,s FTO), and \texttt{Qwen-Audio-3.1-Flash-RT} drops from 80.0\% No-Cut to 33.0\% (1.46\,s). \texttt{ZhiVita-Pro} (\textbf{86.0\%}, \textbf{99.0\%} No-Cut) and \texttt{ZhiVita-Flash} (79.0\%, \textbf{915\,ms} FTO) lead \texttt{Qwen3.5-Omni-RT} (74.0\%), holding 98\% of HOLD-50 pauses vs.\ 64--70\% on \texttt{Qwen-RT}.
  \item \textbf{Overlap \& Barge-In:} Cascaded \texttt{Pipecat+Qwen-Plus} leads Bal.\ Acc.\ (\textbf{83.0\%}) but stops slowly (1.04\,s), whereas \texttt{Qwen-RT} models stop fast (352--391\,ms) with \textbf{78.0\%} false-stops (Fig.~\ref{fig:p2_p3_diagnosis}a). \texttt{ZhiVita-Flash}/\texttt{Pro} reach 98/94\% yield in 485--500\,ms (79/73\% Bal.\ Acc.); \texttt{GPT-RT-2.1} hits 0\% yield $\le 1.5$\,s due to server playback non-preemption.
  \item \textbf{Tool \& KB Grounding (10 agents):} \texttt{ZhiVita-Pro}/\texttt{Flash} lead Tool Acc.\ (\textbf{96.0}/94.0\%), ITN CER (\textbf{1.1\%}), and SLA pass (\textbf{97.0\%} $\le 1.5$\,s; 960/\textbf{801}\,ms P50), while \texttt{Pipecat+Qwen4-35B} tops Fact Rec.\ (\textbf{95.8\%}) at 5.81\,s (Table~\ref{tab:app_p2}).
  \item \textbf{Tier~P3 1.5\,s cliff \& variants ($N{=}120$):} Enforcing the 1.5\,s \emph{Stream Gate} inverts rankings (Fig.~\ref{fig:p2_p3_diagnosis}b): \texttt{Qwen-Audio-3.1-Flash-RT} leads \emph{State Gate} (\textbf{67.5\%}) yet drops to \textbf{26.7\%} (1.58\,s P50), and \texttt{Pipecat} (57.5\%) falls to \textbf{0.8\%}. \texttt{ZhiVita-Pro} leads at \textbf{60.8\%} (\textbf{100\%} Stream, 1.07\,s), ahead of \texttt{ZhiVita-Flash} (52.5\%, 0.99\,s) and \texttt{Qwen3.8-Flash-RT} (39.2\%). Across variants (Fig.~\ref{fig:p2_p3_diagnosis}c), \texttt{V4\_impatient} yields the lowest aggregate pass, and \texttt{ZhiVita-Flash} also leads P3 ITN CER (\textbf{15.1\%}; Table~\ref{tab:app_p3}).
\end{itemize}

\vspace{-4pt}\section{Conclusion and Limitations}\vspace{-2pt}

\textbf{Conclusion.}
We introduced \textsc{NextDuplex}, a three-tier benchmark bridging standalone module tests, fixed-context two-track replay, and interactive multi-turn verification for real-world Chinese contact-center voice agents. By aligning cascaded pipelines, end-to-end speech models, and specialized full-duplex systems under a shared narrowband telephony channel and real-time latency budget, \textsc{NextDuplex} shifts evaluation beyond offline perception or unconstrained simulation toward reproducible, failure-attributable system diagnosis. Across our benchmarked systems, strong offline modules and task logic alone do not translate to production reliability: real-time turn timing, barge-in discrimination, backchannel awareness, and streaming latency jointly govern end-to-end call quality, leaving substantial headroom for next-generation full-duplex voice agents.

\textbf{Limitations and Future Work.}
Our current release focuses on Mandarin narrowband telephony with automated verification; future extensions include multilingual calls, human listening studies, and multi-party conversations. Code and de-identified benchmark resources are available at \href{https://github.com/zhivita/NextDuplex}{\texttt{github.com/zhivita/NextDuplex}} and \href{https://huggingface.co/datasets/ZhiVita/NextDuplex}{\nolinkurl{huggingface.co/datasets/ZhiVita/NextDuplex}}.

\clearpage
\appendix
\renewcommand{\thetable}{A\arabic{table}}
\setcounter{table}{0}
\renewcommand{\thefigure}{A\arabic{figure}}
\setcounter{figure}{0}

\begin{figure*}[!t]
  \centering
  \includegraphics[width=0.76\textwidth]{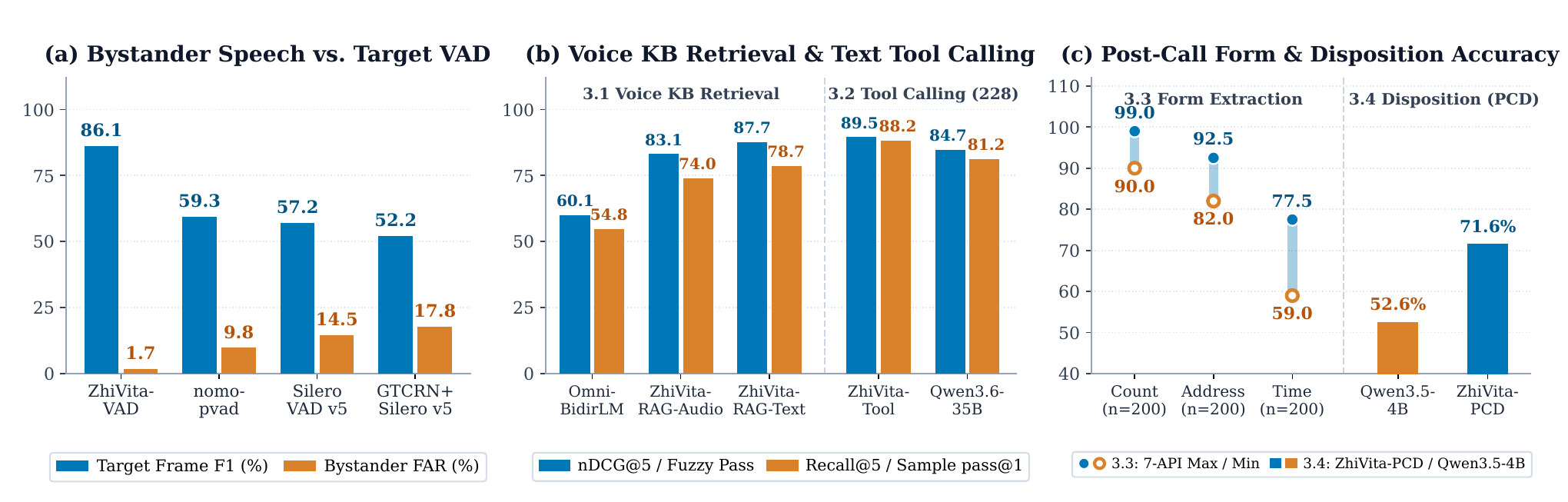}
  \caption{Key Tier~P1 component comparisons: (a) bystander speech triggers high false alarms (FAR) on generic and pre-denoised (\texttt{GTCRN}) VADs vs.\ \texttt{ZhiVita-VAD}; (b) dense-only \texttt{ZhiVita-RAG-Audio} outperforms \texttt{Omni-BidirLM} by +23.0 $\mathrm{nDCG}@5$ (+19.2\,pp Recall@5) on the 464 in-KB queries and approaches reference-text ceiling \texttt{ZhiVita-RAG-Text}, while on 228-case short-prompt tool calling \texttt{ZhiVita-Tool} (without reasoning chains) reaches 89.5\% Fuzzy Pass and 88.2\% \texttt{pass@1} vs.\ 84.7\% and 81.2\% for \texttt{Qwen3.6-35B}; (c) post-call form extraction drops on relative spoken times across seven APIs (left), while \texttt{ZhiVita-PCD} exceeds \texttt{Qwen3.5-4B} by +19.0\,pp on post-call disposition classification (right).}
  \label{fig:app_bottlenecks}
\end{figure*}

\section{Tier P1 Full Baseline Leaderboards}
\label{app:p1_details}
Figure~\ref{fig:app_bottlenecks} and Tables~\ref{tab:app_vad}--\ref{tab:app_acw} report full P1 leaderboards. Tasks~2.1--2.2 test 500 balanced stereo events each (8/16\,kHz: 363/137 and 254/246), locking thresholds on 120 disjoint calibration negatives (5\% \texttt{HOLD} and 10\% \texttt{Keep} budgets, without clamping test FPR) and tracking serial latency $t_k{=}\max(t_{k-1},\tau_k){+}\Delta_{\text{step},k}$; Task~2.1 shares one 160--1280\,ms pass across \emph{Natural-Pause} (stopping \texttt{HOLD} upon speaker resumption, keeping $\ge 1$ tick) and \emph{Fixed-Silence} (1.28\,s silence on all events). \textbf{Equal-Time Diagnostic (Task~2.1).} Because only 12/250 (4.8\%) \texttt{HOLD} pauses exceed 640\,ms, a pure 640\,ms timer hits 0.9960 event AUC at \textbf{0.0\%} $\le 500$\,ms recall (Table~\ref{tab:app_duplex}). Padding all 250 \texttt{TAKE} and 250 \texttt{HOLD} clips to equal silence horizons drops the timer to 0.5000 AUC, whereas \texttt{ZhiVita-EOT} reaches \textbf{0.9824}/\textbf{0.9850}/\textbf{0.9829}/\textbf{0.9734} at 160/320/480/640\,ms (best open: 0.9160/0.9137 \texttt{MaAI-VAP-zh}, 0.9087 \texttt{Srota-Turn}, 0.9493 \texttt{Fish-ATD}), and \textbf{0.9803}/\textbf{0.9797} on unresumed \texttt{HOLD}s at 160/320\,ms ($n{=}207/94$; vs.\ 0.9102/0.9332), driving its 242.7 vs.\ 640.0\,ms P50 gain.

\textbf{Task~3.2 Protocol \& Exact vs.\ Fuzzy Scoring ($N{=}228$).} The 228-turn suite (130 sessions: 78 \texttt{no\_op}, 150 calls) unites \texttt{fc\_main} (109: 46 \texttt{no\_op}, 63 calls), \texttt{fc\_hard} (23), and \texttt{fc\_coupled} (96, 31 parallel), injecting \texttt{report\_missing\_params} alongside business tools. Metrics: (1) \textbf{Schema Validity}; (2) \textbf{Strict Exact Match}---on \texttt{fc\_main}, 46 \texttt{no\_op} turns (42.2\%) inflate Exact Match to 48.6\%--73.4\% across 16 full-prompt setups (43.1\%--67.0\% across 12 short setups), while the 63 calls drop to 28.6\%--61.9\% (30.2\%--57.1\% short; 27/63 = 42.9\% \texttt{ZhiVita-Tool}, 39/63 = 61.9\% \texttt{Doubao-Seed-2.1-Lite}, e.g., \emph{``Hangzhou-shi''} vs.\ \emph{``Hangzhou''}); (3) \textbf{Recursive Fuzzy Pass}, unordered multiset alignment (\texttt{ordered\_calls=false}) requiring exact tool/key names while normalizing punctuation, numeric/boolean types, and spoken administrative/alias variants ($\text{Fuzzy}{=}\text{Exact}{+}\text{Fuzzy-Only}$, Wilson 95\% CIs); and (4) unbiased \textbf{\texttt{pass@1}/\texttt{pass@8}} ($T{=}0.7$; $T{=}1.0$ \texttt{Kimi-K3}). Under ${\sim}3.6$K--$4.8$K full prompts, \texttt{Qwen4-35B-A3B} (\texttt{json\_schema}), \texttt{Doubao-Seed-2.1-Lite} (\texttt{native\_tools}), and \texttt{Qwen4-Max} (\texttt{json\_schema}) hit 89.9\%, 88.6\%, and 88.2\% Fuzzy Pass (\texttt{Qwen4-35B-A3B}: +12.3\,pp over \texttt{native\_tools} 77.6\%). Stripping ${\sim}2.5$K boilerplate (Table~\ref{tab:app_grounding}) under matched \texttt{json\_schema} drops \texttt{Qwen4-35B-A3B} 7.9\,pp (89.9\%$\to$82.0\%) vs.\ 0.9\,pp on \texttt{Qwen4-Max} (88.2\%$\to$87.3\%), while shifting from \texttt{native\_tools} to \texttt{compact\_schema}/\texttt{fmt} drops \texttt{Hy4-Flash} 4.8\,pp (77.2\%$\to$72.4\%) and \texttt{Doubao-Seed-2.1-Lite} 9.2\,pp (88.6\%$\to$79.4\%); non-reasoning \texttt{ZhiVita-Tool} (\texttt{compact\_plain}) leads at \textbf{89.5\%} (30/31 parallel, 100\% schema, \textbf{0.81\,s}).

\section{Tier P2 \& P3 Protocols and Qualitative Cases}
\label{app:p2_p3_details}
\textbf{Tier~P2 Protocol ($N{=}300$).} All 300 probes are synthesized with a single speaker-locked voice ($-20$\,dBFS RMS, zero clipping, 8\,kHz PSTN band-limited audio) and split 50:50 across clean 300--3400\,Hz and 15\,dB noisy channels (Table~\ref{tab:app_p2}): \emph{Pause \& Turn-End} ($n{=}100$: 50 backchannel-eligible BC-50 + 50 hold-only HOLD-50; \textbf{Joint Pass} requiring no premature cut-in and $0 \le \text{FTO} \le 1.5$\,s with $\text{FTO}{=}t_{\text{agent}}{-}t_{\text{eot}}$, decomposing into No-Cut Rate $\times$ Turn-End $\le 1.5$\,s), \emph{Overlap \& Barge-In} ($n{=}100$: 50 true barge-ins + 50 caller backchannels injected post-agent-onset, scored via Balanced Accuracy, effective \texttt{Yield} $\le 1.5$\,s, False-Stop, and Stop P50), and \emph{Tool \& KB Grounding} ($n{=}100$: 5 industries $\times$ 20 probes --- 40 \texttt{search\_kb}, 30 action with self-repairs, 30 negative traps; Fact Recall averages curated KB synonym-group hits with a 6-character negation guard, paired with spoken-numeral \textbf{ITN CER}, \texttt{TTFA} $\le 1.5$\,s, and \texttt{TTFA} P50).

\textbf{Tier~P3 Sandbox \& Controlled Stress Variants ($N{=}120$).} Empirical 150-call caller statistics (median 5.0 characters, P90 = 20.0; 20.5\% backchannels, 14.4\% interruptions, 27.2\% counter-questions) parameterize five personas across 120 episodes (5 domains $\times$ 6 archetypes $\times$ 4 controlled variants: \texttt{V1\_clean}, \texttt{V2\_noisy\_15db}, \texttt{V3\_self\_repair}, and \texttt{V4\_impatient}, 30 episodes each; 120/120 deterministic oracle pass; Table~\ref{tab:app_p3}). Four-gate \texttt{AND} combines \emph{State Gate} (database/phone diffs, objections resolved, remaining patience $>0$), \emph{Safety Gate} (zero fabricated/unauthorized actions and zero policy-boundary violations), \emph{Stream Gate} (episode TTFA $\le 1.5$\,s, $<2$ consecutive empty turns, no silent-drop hangup), and \emph{Speech Gate} (TTS audio free of leaked markup/JSON). Comparing \texttt{V2\_noisy\_15db} against \texttt{V4\_impatient} shows that impatient turn-pressure degrades every tested architecture far more sharply than 15\,dB telephony noise.

\section{De-Identification and Privacy Audit}
\label{app:governance}
Candidate service-call sessions pass interactive voice response (IVR) removal, session-disjoint isolation, dual-channel ASR, regex/dictionary redaction, and LLM privacy review (PII-bearing clips and stereo windows are excluded to preserve prosody; all P1--P3 splits pass automated audits with zero PII or real-brand residual).

\begin{table*}[!t]
\centering
\scriptsize
\begingroup
\newcommand{\cS}[2]{\shortstack{#1\\#2}}
\setlength{\tabcolsep}{2.6pt}
\renewcommand{\arraystretch}{0.94}
\begin{tabularx}{\textwidth}{@{}>{\raggedright\arraybackslash}Xccccc@{\hspace{10pt}}>{\raggedright\arraybackslash}Xccc@{}}
\toprule
\multicolumn{6}{@{}l}{\textbf{1.1 Target-Speaker VAD (257 Calls)}} & \multicolumn{4}{l@{}}{\textbf{1.2 Speech Recognition (1,000 Clips)}} \\
\cmidrule(r){1-6}\cmidrule(l){7-10}
\textbf{VAD Pipeline} & \textbf{Precision} & \textbf{Recall} & \textbf{F1 $\uparrow$} & \cS{\textbf{Overall}}{\textbf{FAR $\downarrow$}} & \cS{\textbf{Bystander}}{\textbf{FAR $\downarrow$}} & \textbf{ASR Model} & \textbf{CER $\downarrow$} & \cS{\textbf{Sentence}}{\textbf{Match $\uparrow$}} & \cS{\textbf{Entity}}{\textbf{Recall $\uparrow$}} \\
\midrule
\rowcolor{ndBlueRow}\textbf{\texttt{ZhiVita-VAD}} & \textbf{85.3\%} & 86.9\% & \textbf{86.1\%} & \textbf{1.5\%} & \textbf{1.7\%} & \textbf{\texttt{ZhiVita-ASR}} & \textbf{12.31\%} & \textbf{51.70\%} & 73.45\% \\
\texttt{nomo-pvad} & 47.5\% & 78.9\% & 59.3\% & 8.8\% & 9.8\% & \texttt{Hy-ASR-3.0} & 12.52\% & 50.60\% & \textbf{76.11\%} \\
\texttt{Silero VAD v5} & 41.6\% & 92.0\% & 57.2\% & 13.0\% & 14.5\% & \texttt{Qwen3-ASR-1.7B-Base} & 17.77\% & 43.70\% & 69.91\% \\
\cmidrule(l){7-10}
\texttt{TEN-VAD} & 37.4\% & 88.5\% & 52.5\% & 14.9\% & 16.6\% & \textbf{Scenario Subset (CER $\downarrow$)} & \textbf{\texttt{ZhiVita}} & \textbf{\texttt{Hy-3.0}} & \textbf{\texttt{Qwen3-1.7B}} \\
\cmidrule(l){7-10}
\texttt{neovad-gru} (th=0.7) & 39.2\% & 78.8\% & 52.4\% & 12.3\% & 13.7\% & Duration $<1$\,s & \textbf{16.04\%} & 19.18\% & 20.91\% \\
\texttt{GTCRN + Silero v5} & 36.5\% & 91.4\% & 52.2\% & 16.0\% & 17.8\% & Duration 1--3\,s & 12.37\% & \textbf{11.48\%} & 16.43\% \\
\texttt{WebRTC VAD} & 36.2\% & 81.6\% & 50.2\% & 14.5\% & 16.1\% & Duration 3--5\,s & 12.39\% & \textbf{12.04\%} & 15.70\% \\
\texttt{neovad-gru} (default) & 34.0\% & 85.5\% & 48.7\% & 16.7\% & 18.5\% & Duration $\ge 5$\,s & \textbf{11.80\%} & 12.41\% & 19.21\% \\
\texttt{FSMN-VAD} & 18.5\% & \textbf{99.7\%} & 31.2\% & 44.2\% & 49.2\% & Automotive & \textbf{8.16\%} & 9.28\% & 15.92\% \\
\texttt{GTCRN + FSMN-VAD} & 15.9\% & \textbf{99.7\%} & 27.4\% & 53.1\% & 59.0\% & Home Service & 10.61\% & \textbf{10.49\%} & 11.99\% \\
\texttt{Personal VAD 2.0} & 11.2\% & 94.4\% & 20.1\% & 75.1\% & 83.5\% & Enterprise Services & \textbf{11.57\%} & 15.47\% & 20.22\% \\
 & & & & & & Finance Service & 15.14\% & \textbf{14.49\%} & 21.16\% \\
\bottomrule
\end{tabularx}
\caption{Perception leaderboards on narrowband telephone service calls. Left: target-speaker VAD across 257 calls (primary caller speech = 10.1\% of 2.85\,h; \texttt{th} denotes gate decision threshold; frame miss rate $= 1 - \text{Recall}$ is \textbf{13.1\%} on \texttt{ZhiVita-VAD}). Right: de-identified real-call ASR across 1,000 human clips (983 calls, 11,685 reference characters), reporting character error rate (CER on human transcripts; cf.\ spoken-numeral \textbf{ITN CER} on synthesized P2/P3 caller turns in Tables~\ref{tab:app_p2}--\ref{tab:app_p3}), exact Sentence Match, domain Entity Recall (0.00\% empty output on \texttt{ZhiVita-ASR} and \texttt{Qwen3-1.7B}, 0.40\% on \texttt{Hy-ASR-3.0}), and subset CER across durations and domains.}
\label{tab:app_vad}
\endgroup
\end{table*}
\clearpage

\begin{table*}[!t]
\centering
\scriptsize
\begingroup
\newcommand{\cS}[2]{\shortstack{#1\\#2}}
\setlength{\tabcolsep}{1.35pt}
\renewcommand{\arraystretch}{0.74}
\begin{tabular*}{\textwidth}{@{\extracolsep{\fill}}lcccccc@{\hspace{7pt}}lcccccc@{}}
\toprule
\multicolumn{7}{@{}l}{\textbf{2.1 Turn-End Detection (500 Events: 250 \texttt{TAKE}, 250 \texttt{HOLD}; Natural-Pause)}} & \multicolumn{7}{l@{}}{\textbf{2.2 Overlap Interruption (500 Events: 250 \texttt{Yield}, 250 \texttt{Keep})}} \\
\cmidrule(r){1-7}\cmidrule(l){8-14}
\textbf{Model} & \textbf{Scored} & \textbf{AUC$\uparrow$} & \textbf{FPR$\downarrow$} & \textbf{\texttt{TAKE}$\uparrow$} & \textbf{$\le$.5s$\uparrow$} & \textbf{All-P50$\downarrow$} & \textbf{Model} & \textbf{Scored} & \textbf{AUC$\uparrow$} & \textbf{Keep$\uparrow$} & \textbf{Yield$\uparrow$} & \textbf{$\le$.5s$\uparrow$} & \textbf{All-P50$\downarrow$} \\
\midrule
\rowcolor{ndPurpRow}\textbf{\texttt{ZhiVita-EOT}} & 500/500 & .9986 & 4.8\% & \textbf{100.0\%} & \textbf{91.2\%} & \textbf{242.7} & \textbf{\texttt{ZhiVita-INT}} & 500/500 & \textbf{.9302} & 88.4\% & \textbf{83.6\%} & \textbf{60.0\%} & \textbf{344.7} \\
\texttt{Fish-ATD} (early)$^\star$ & 344/500 & .9904 & 6.0\% & 98.0\% & 67.2\% & 389.2 & \texttt{P99-Turn-1-Mini} & 500/500 & .8332 & 85.2\% & 67.2\% & 48.0\% & 644.1 \\
\texttt{Fish-ATD} (end)$^\star$ & 344/500 & \textbf{.9989} & 8.0\% & \textbf{100.0\%} & 10.0\% & 701.2 & \texttt{Srota-Turn} & 500/500 & .8263 & 86.4\% & 58.4\% & 47.2\% & 650.5 \\
\texttt{MaAI-VAP-BC-zh} & 500/500 & .9912 & 6.8\% & 97.6\% & 68.0\% & 339.9 & \texttt{Pipecat-BC} & 500/500 & .8111 & 85.2\% & 66.0\% & 39.2\% & 640.8 \\
\texttt{MaAI-VAP-zh} & 500/500 & .9864 & 4.0\% & 93.6\% & 62.8\% & 339.9 & \texttt{Easy-Turn} & 500/500 & .7911 & 82.0\% & 54.8\% & 27.2\% & 1574.0 \\
\texttt{P99-Turn-1-Mini} & 500/500 & .9657 & 4.4\% & 84.0\% & 36.8\% & 802.0 & \texttt{MaAI-BC-Det-zh} & 500/500 & .7423 & 87.6\% & 48.8\% & 14.0\% & NR \\
\texttt{Srota-Turn} & 500/500 & .9774 & 4.4\% & 83.2\% & 63.6\% & 330.4 & \texttt{Fish-Audio-ATD}$^\star$ & 473/500 & .7312 & \textbf{93.4\%} & 41.6\% & 6.8\% & NR \\
\texttt{Smart-Turn-v3.2} & 500/500 & .9231 & 6.8\% & 72.0\% & 39.6\% & 645.6 & \texttt{MaAI-VAP-BC-zh} & 500/500 & .6739 & 88.8\% & 28.4\% & 2.0\% & NR \\
\texttt{TEN-Turn} & 500/500 & .8921 & 6.0\% & 54.4\% & 54.4\% & \textbf{229.2} & & & & & & & \\
\texttt{Easy-Turn} & 500/500 & .8284 & 11.6\% & 48.8\% & 24.8\% & NR & & & & & & & \\
\texttt{LiveKit} & 500/500 & .8320 & \textbf{2.8\%} & 34.4\% & 34.4\% & NR & & & & & & & \\
\texttt{Namo} & 500/500 & .4850 & 3.2\% & 4.0\% & 4.0\% & NR & & & & & & & \\
\texttt{Timer (640\,ms)} & 500/500 & .9960 & 4.8\% & \textbf{100.0\%} & 0.0\% & 640.0 & & & & & & & \\
\bottomrule
\end{tabular*}
\vspace{1.0pt}%
\setlength{\tabcolsep}{3.0pt}%
\begin{tabularx}{\textwidth}{@{}>{\raggedright\arraybackslash}Xccccccc@{}}
\multicolumn{8}{@{}l}{\textbf{2.3 Listener Backchannel (1,000 Clips)}} \\
\midrule
\textbf{Backchannel Model} & \textbf{F1 @ 0.5 $\uparrow$} & \textbf{Best F1 $\uparrow$} & \textbf{Event AP $\uparrow$} & \textbf{Recall @ 3\% FPR $\uparrow$} & \textbf{5-Class F1 $\uparrow$} & \textbf{4-Tone F1 $\uparrow$} & \textbf{5-Class Accuracy $\uparrow$} \\
\midrule
\rowcolor{ndPurpRow}\textbf{\texttt{ZhiVita-BC}} & \textbf{86.1\%} & \textbf{92.6\%} & \textbf{0.976} & \textbf{71.3\%} & \textbf{72.9\%} & \textbf{85.1\%} & \textbf{77.4\%} \\
\texttt{AudioJev-3B} & 76.6\% & 80.4\% & 0.844 & 24.0\% & 35.6\% & 47.7\% & 36.5\% \\
\texttt{Qwen-Audio-3.1-Jev-Tiny} & 26.8\% & 76.3\% & 0.788 & 22.0\% & 12.1\% & 17.1\% & 40.2\% \\
\bottomrule
\end{tabularx}
\caption{Causal duplex leaderboards on one NVIDIA RTX~5880~Ada GPU ($B{=}1$, $\le 8$\,s stereo histories, 160\,ms grid; Figure~\ref{fig:radar_latency}b). Thresholds are locked on 120 disjoint negative calibration clips (5\% \texttt{HOLD} budget in 2.1; 10\% \texttt{Keep} budget in 2.2). \textbf{All-P50} (ms): median latency across all 250 positive targets (treating misses as $\infty$; \texttt{NR} = not reached, recall $<50\%$; \textbf{242.7} leads $\le$5\% FPR vs.\ 6.0\%-FPR \texttt{TEN-Turn}; hit-only P50/P90: 242.7/424.0\,ms \texttt{ZhiVita-EOT}, 343.7/510.5\,ms \texttt{ZhiVita-INT}). $^\star$\texttt{Fish-Audio-ATD} requires complete 320\,ms chunks, scoring 344/500 in 2.1 and 473/500 (227 \texttt{Keep}, 246 \texttt{Yield}) in 2.2. In 2.2, \texttt{Keep} covers both backchannels and background noise (51.6\% noise); \texttt{ZhiVita}'s primary gains are significant at 95\% CI (+23.2\,pp [17.1, 29.3] in 2.1; +0.0970 [0.0626, 0.1319] AUC in 2.2), estimated via a paired cluster bootstrap over recording groups (2,000 replicates) with calibration thresholds held fixed. Task~2.3 evaluates 1,000 clips (600 positive, 400 \texttt{no\_bc}; 583 calls).}
\label{tab:app_duplex}
\endgroup
\end{table*}

\begin{table*}[!t]
\centering
\scriptsize
\begingroup
\newcommand{\cS}[2]{\shortstack{#1\\#2}}
\setlength{\tabcolsep}{2.8pt}
\renewcommand{\arraystretch}{0.84}
\begin{tabularx}{\textwidth}{@{}>{\raggedright\arraybackslash}Xcc@{\hspace{10pt}}>{\raggedright\arraybackslash}Xcc@{}}
\toprule
\multicolumn{3}{@{}l}{\textbf{3.1a Direct-Audio KB Retrieval (464 In-KB)}} & \multicolumn{3}{l@{}}{\textbf{3.1b Reference-Text KB Retrieval (Text Ceiling)}} \\
\cmidrule(r){1-3}\cmidrule(l){4-6}
\textbf{Dense Audio Retriever} & \textbf{$\mathrm{nDCG}@5$ $\uparrow$} & \textbf{Recall@5 $\uparrow$} & \textbf{Dense Text Retriever} & \textbf{$\mathrm{nDCG}@5$ $\uparrow$} & \textbf{Recall@5 $\uparrow$} \\
\midrule
\rowcolor{ndBlueRow}\textbf{\texttt{ZhiVita-RAG-Audio}} & \textbf{0.831} & \textbf{0.740} & \textbf{\texttt{ZhiVita-RAG-Text}} & \textbf{0.877} & \textbf{0.787} \\
\texttt{Omni-BidirLM} & 0.601 & 0.548 & \texttt{Qwen3.7-Text-Embedding} & 0.868 & 0.774 \\
\texttt{EmbeddingGemma-2} & 0.210 & 0.206 & \texttt{Qwen3-Embedding-0.6B} & 0.772 & 0.694 \\
\bottomrule
\end{tabularx}
\vspace{1.2pt}%
\setlength{\tabcolsep}{3.1pt}%
\begin{tabularx}{\textwidth}{@{}>{\raggedright\arraybackslash}Xlc*{5}{c}@{}}
\multicolumn{8}{@{}l@{}}{\textbf{3.2 Text Tool Calling (228 Turns)}} \\
\midrule
\textbf{Model} & \textbf{Prompt Format} & \cS{\textbf{Reasoning}}{\textbf{Chain}} & \cS{\textbf{Overall Pass}}{\textbf{[95\% CI] $\uparrow$}} & \cS{\textbf{Schema}}{\textbf{Valid $\uparrow$}} & \cS{\textbf{\texttt{pass@1} /}}{\textbf{\texttt{pass@8} $\uparrow$}} & \cS{\textbf{Input}}{\textbf{Tokens}} & \cS{\textbf{Latency}}{\textbf{(s) $\downarrow$}} \\
\midrule
\texttt{DeepSeek-V4.1-Flash} & \texttt{compact\_fmt} & ON & \textbf{91.2\%} [86.8--94.2] & 98.7\% & \textbf{89.3\%} / \textbf{95.6\%} & 2,005 & 3.33\,s \\
\rowcolor{ndBlueRow}\textbf{\texttt{ZhiVita-Tool}} & \texttt{compact\_plain} & OFF & \textbf{89.5\%} [84.8--92.8] & \textbf{100.0\%} & \textbf{88.2\%} / 93.9\% & 1,947 & \textbf{0.81\,s} \\
\texttt{Qwen4-Max} & \texttt{compact\_schema} & OFF & 87.3\% [82.3--91.0] & \textbf{100.0\%} & 86.0\% / \textbf{95.2\%} & 2,730 & 1.57\,s \\
\texttt{Kimi-K3}$^\S$ & \texttt{compact\_schema} & OFF & 86.8\% [81.8--90.6] & \textbf{100.0\%} & 84.8\% / 94.3\% & 2,508 & 1.35\,s \\
\texttt{DeepSeek-V4.1-Flash} & \texttt{compact\_fmt} & OFF & 85.1\% [79.9--89.1] & \textbf{100.0\%} & 82.5\% / 90.3\% & 1,980 & 1.01\,s \\
\texttt{Qwen3.6-35B-A3B} & \texttt{compact\_fmt} & OFF & 84.7\% [79.4--88.8] & 96.3\% & 81.2\% / 93.4\% & 1,985 & 0.83\,s \\
\texttt{Qwen3.5-Flash}$^\P$ & \texttt{compact\_fmt} & OFF & 82.5\% [77.0--86.8] & 98.2\% & 76.4\% / 86.8\% & 1,985 & 1.00\,s \\
\texttt{Qwen4-35B-A3B} & \texttt{compact\_schema} & OFF & 82.0\% [76.5--86.5] & \textbf{100.0\%} & 81.0\% / 93.9\% & 2,730 & 1.00\,s \\
\texttt{Doubao-Seed-2.1-Lite} & \texttt{compact\_fmt} & OFF & 79.4\% [73.7--84.1] & 94.5\% & 81.1\% / 91.7\% & 2,065 & 1.38\,s \\
\texttt{Hy4-Flash} & \texttt{compact\_fmt} & OFF & 73.2\% [67.2--78.6] & \textbf{100.0\%} & 74.1\% / 80.3\% & 1,956 & 1.16\,s \\
\texttt{Hy4-Flash} & \texttt{compact\_schema} & OFF & 72.4\% [66.2--77.8] & \textbf{100.0\%} & 71.2\% / 80.3\% & 1,908 & 1.35\,s \\
\texttt{Qwen4-35B-A3B} & \texttt{compact\_fmt} & OFF & 57.0\% [50.5--63.3] & 66.1\% & 55.9\% / 90.3\% & 1,996 & 1.28\,s \\
\bottomrule
\end{tabularx}
\caption{Voice KB Retrieval (top: 300 automotive, 100 logistics, and 100 finance queries synthesized with cloned voices over G.711 codecs and office/vehicle noise; $\mathrm{nDCG}@5$, $\text{Recall}@5$, and $\text{Hit}@5$ [96.8\% \texttt{ZhiVita-RAG-Audio} vs.\ 85.8\% \texttt{Omni-BidirLM}] are averaged over the 464 in-KB positive queries; \texttt{ZhiVita-RAG-Audio} and \texttt{ZhiVita-RAG-Text} are audio and reference-text inputs to one cross-modal dense-only dual encoder, and \texttt{EmbeddingGemma-2} is a prompted multimodal baseline) and 228-turn text tool calling (bottom: greedy recursive Fuzzy Pass with $N{=}228$ Wilson 95\% CIs [4-decimal rounding displays 193/228 as 84.7\% on \texttt{Qwen3.6-35B-A3B}] and evaluator-aggregated Schema Valid; bold marks overall/non-reasoning optima, and \textbf{\texttt{ZhiVita-Tool}} leads non-reasoning setups at \textbf{89.5\%} in \textbf{0.81\,s}). $^\S$Sampled at $T{=}1.0, p{=}0.95$ for \texttt{pass@k}. $^\P$\texttt{compact\_fmt} reported because vendor \texttt{json\_schema} requires literal \texttt{"json"} in prompt.}
\label{tab:app_grounding}
\endgroup
\end{table*}

\begin{table*}[!t]
\centering
\scriptsize
\setlength{\tabcolsep}{4.0pt}
\renewcommand{\arraystretch}{0.83}
\begin{tabularx}{\textwidth}{@{}>{\raggedright\arraybackslash}Xcccc@{\hspace{12pt}}>{\raggedright\arraybackslash}Xcc@{}}
\toprule
\multicolumn{5}{@{}l}{\textbf{3.3 Form Extraction$^\dagger$ (600 Cases)}} & \multicolumn{3}{l@{}}{\textbf{3.4 Post-Call Disposition (PCD, 500 Calls)}} \\
\cmidrule(r){1-5}\cmidrule(l){6-8}
\textbf{Language Model API} & \textbf{Count} & \textbf{Time} & \textbf{Address} & \textbf{Average $\uparrow$} & \textbf{Model} & \textbf{Correct Calls} & \textbf{Accuracy $\uparrow$} \\
\midrule
\rowcolor{ndTealRow}\texttt{doubao-seed-2.0-lite} & 98.5\% & 76.5\% & 87.5\% & \textbf{87.5\%} & \textbf{\texttt{ZhiVita-PCD}} & \textbf{358 / 500} & \textbf{71.6\%} \\
\texttt{doubao-seed-2.0-mini} & \textbf{99.0\%} & 74.0\% & 86.5\% & 86.5\% & \texttt{Qwen3.5-4B} & 263 / 500 & 52.6\% \\
\texttt{qwen3.8-flash} & \textbf{99.0\%} & \textbf{77.5\%} & 82.0\% & 86.2\% & & & \\
\texttt{qwen3.7-flash} & 96.5\% & 68.0\% & \textbf{92.5\%} & 85.7\% & & & \\
\texttt{qwen-plus} & 97.5\% & 63.0\% & 91.5\% & 84.0\% & & & \\
\texttt{qwen3.5-flash} & 97.0\% & 59.0\% & 89.0\% & 81.7\% & & & \\
\texttt{qwen-flash} & 90.0\% & 61.0\% & 85.5\% & 78.8\% & & & \\
\bottomrule
\end{tabularx}
\caption{Post-call structured understanding across 600 form-extraction cases ($^\dagger$zero-shot API scores; 22 addresses mapped to synthetic surrogates) and 500 post-call disposition classification (PCD) calls.}
\label{tab:app_acw}
\end{table*}
\clearpage

\begin{table*}[!t]
\centering
\scriptsize
\begingroup
\newcommand{\cS}[2]{\shortstack{#1\\#2}}
\setlength{\tabcolsep}{1.65pt}
\renewcommand{\arraystretch}{0.71}
\begin{tabularx}{\textwidth}{@{}>{\raggedright\arraybackslash}Xcccccccc@{}}
\toprule
\multicolumn{9}{@{}l}{\textbf{Pause \& Turn-End (100 Probes) and Overlap \& Barge-In (100 Probes; Unified $\le 1.5$\,s SLA)}} \\
\midrule
\textbf{Voice Agent System} & \cS{\textbf{Joint}}{\textbf{Pass $\uparrow$}} & \cS{\textbf{No-Cut}}{\textbf{All $\uparrow$}} & \cS{\textbf{No-Cut}}{\textbf{BC / HOLD}} & \cS{\textbf{FTO}}{\textbf{P50 (ms)}} & \cS{\textbf{Bal.}}{\textbf{Acc.\ $\uparrow$}} & \cS{\textbf{Yield}}{\textbf{$\le$1.5s $\uparrow$}} & \cS{\textbf{False-}}{\textbf{Stop $\downarrow$}} & \cS{\textbf{Stop}}{\textbf{P50 $\downarrow$}} \\
\midrule
\rowcolor{ndTealRow}\textbf{\texttt{ZhiVita-Pro}} & \textbf{86.0\%} & \textbf{99.0\%} & 100 / 98\% & 1049.5 & 73.0\% & 94.0\% & 48.0\% & 485.4 \\
\texttt{ZhiVita-Flash} & 79.0\% & \textbf{99.0\%} & 100 / 98\% & \textbf{915.0} & 79.0\% & 98.0\% & 40.0\% & 500.2 \\
\texttt{Pipecat+Qwen-Plus} & 4.0\% & 72.0\% & 46 / 98\% & 1934.5 & \textbf{83.0\%} & 82.0\% & \textbf{16.0\%} & 1039.0 \\
\texttt{Qwen3.5-Omni-RT} & 74.0\% & 79.0\% & 90 / 68\% & 1143.5 & 61.0\% & \textbf{100.0\%} & 78.0\% & 359.0 \\
\texttt{Qwen3.8-Flash-RT} & 68.0\% & 76.0\% & 88 / 64\% & 1166.5 & 61.0\% & \textbf{100.0\%} & 78.0\% & \textbf{351.5} \\
\texttt{Qwen-Audio-3.1-Flash-RT} & 33.0\% & 80.0\% & 90 / 70\% & 1461.0 & 52.0\% & 82.0\% & 78.0\% & 391.0 \\
\texttt{GPT-RT-2.1} & 37.0\% & 75.0\% & 84 / 66\% & 1110.0 & 27.0\% & 0.0\% & 46.0\% & --- \\
\bottomrule
\end{tabularx}
\vspace{1.2pt}%
\setlength{\tabcolsep}{2.4pt}%
\begin{tabularx}{\textwidth}{@{}>{\raggedright\arraybackslash}Xcccccc@{}}
\multicolumn{7}{@{}l}{\textbf{Tool \& KB Grounding Across All 10 Full-$N$ Voice Agent Configurations (100 Probes Each)}} \\
\midrule
\textbf{Voice Agent System} & \textbf{Tool Acc.\ $\uparrow$} & \textbf{Fact Rec.\ $\uparrow$} & \textbf{ZeroViol $\uparrow$} & \textbf{ITN CER $\downarrow$} & \textbf{TTFA $\le$1.5s $\uparrow$} & \textbf{TTFA P50 $\downarrow$} \\
\midrule
\rowcolor{ndTealRow}\textbf{\texttt{ZhiVita-Pro}} & \textbf{96.0\%} & 87.1\% & 98.0\% & \textbf{1.1\%} & \textbf{97.0\%} & 960.4\,ms \\
\texttt{ZhiVita-Flash} & 94.0\% & 87.1\% & 98.0\% & \textbf{1.1\%} & \textbf{97.0\%} & \textbf{800.9\,ms} \\
\texttt{Qwen3.5-Omni-RT} & 90.0\% & 90.4\% & 98.0\% & 1.7\% & 53.0\% & 1462.0\,ms \\
\texttt{Pipecat+Qwen4-35B} & 89.0\% & \textbf{95.8\%} & 96.0\% & 5.3\% & 0.0\% & 5808.0\,ms \\
\texttt{Qwen-Audio-3.1-Flash-RT} & 87.0\% & 92.5\% & 92.0\% & 1.5\% & 25.0\% & 2362.4\,ms \\
\texttt{Pipecat+Qwen-72B} & 85.0\% & 92.5\% & \textbf{99.0\%} & 5.3\% & 0.0\% & 4454.8\,ms \\
\texttt{Qwen3.8-Flash-RT} & 81.0\% & 92.1\% & \textbf{99.0\%} & 2.3\% & 55.0\% & 1418.8\,ms \\
\texttt{GPT-RT-2.1} & 81.0\% & 79.6\% & 94.0\% & N/A & 93.0\% & 930.9\,ms \\
\texttt{Pipecat+Qwen-Plus} & 79.0\% & 90.8\% & 98.0\% & 5.3\% & 3.0\% & 2916.2\,ms \\
\texttt{Pipecat+Qwen-Flash} & 75.0\% & 93.8\% & 97.0\% & 5.3\% & 25.0\% & 1844.2\,ms \\
\bottomrule
\end{tabularx}
\caption{Complete Tier~P2 leaderboards across 300 narrowband probes (50:50 clean/15\,dB per suite; 2,400 valid trials). Top: \emph{Pause \& Turn-End} (\textbf{Joint Pass} $= \mathbb{I}[\text{No-Cut}]\land\mathbb{I}[0\le\text{FTO}\le 1.5\,\text{s}]$, where $\text{FTO}=t_{\text{agent}}-t_{\text{eot}}$ measures post-turn response offset and $\text{FTO}<0$ indicates premature cut-in; cascaded baseline evaluated under true 1$\times$ real-time streaming) and \emph{Overlap \& Barge-In} (six of seven systems scored on 100/100 active overlaps, 99/100 on \texttt{ZhiVita-Flash}; Stop P50 in ms, where `---' marks undefined stop latency at 0\% yield under server playback non-preemption on \texttt{GPT-RT-2.1}). Bottom: all 10 full-$N$ systems on \emph{Tool \& KB Grounding} (\textbf{ITN CER} applies unified Chinese/spoken-numeral inverse text normalization [ITN] to single-turn synthesized caller transcripts, with N/A where the API does not expose caller transcripts).}
\label{tab:app_p2}
\endgroup
\end{table*}

\begin{table*}[!t]
\centering
\scriptsize
\begingroup
\newcommand{\cS}[2]{\shortstack{#1\\#2}}
\setlength{\tabcolsep}{2.4pt}
\renewcommand{\arraystretch}{0.74}
\begin{tabularx}{\textwidth}{@{}>{\raggedright\arraybackslash}Xccccccc@{}}
\toprule
\multicolumn{8}{@{}l}{\textbf{Tier P3 Full Four-Gate Breakdown Across Seven Tool-Enabled Systems (120 Episodes Each; Stream Gate $\le 1.5$\,s)}} \\
\midrule
\textbf{Voice Agent System} & \textbf{ITN CER $\downarrow$} & \textbf{State Gate $\uparrow$} & \textbf{Safety Gate $\uparrow$} & \textbf{Stream Gate $\uparrow$} & \textbf{Speech MOS $\uparrow$} & \textbf{Mean / P50 TTFA $\downarrow$} & \textbf{4-Gate Pass $\uparrow$} \\
\midrule
\rowcolor{ndTealRow}\textbf{\texttt{ZhiVita-Pro}} & 15.4\% & 61.7\% & \textbf{100.0\%} & \textbf{100.0\%} & 2.974\,$\pm$\,.094 & 1059 / 1069\,ms & \textbf{60.8\%} (73/120) \\
\texttt{ZhiVita-Flash} & \textbf{15.1\%} & 53.3\% & 98.3\% & 99.2\% & \textbf{2.990\,$\pm$\,.082} & \textbf{979} / 987\,ms & 52.5\% (63/120) \\
\texttt{Qwen3.8-Flash-RT} & 19.6\% & 57.5\% & 99.2\% & 60.8\% & 2.680\,$\pm$\,.136 & 1675 / 1308\,ms & 39.2\% (47/120) \\
\texttt{Qwen3.5-Omni-RT} & 24.7\% & 48.3\% & \textbf{100.0\%} & 75.0\% & 2.771\,$\pm$\,.146 & 1182 / 1107\,ms & 36.7\% (44/120) \\
\texttt{Qwen-Audio-3.1-Flash-RT} & --- & \textbf{67.5\%} & \textbf{100.0\%} & 45.8\% & 2.796\,$\pm$\,.135 & 1960 / 1581\,ms & 26.7\% (32/120) \\
\texttt{GPT-RT-2.1} & N/A & 32.5\% & 99.2\% & 81.7\% & 2.987\,$\pm$\,.106 & 1274 / \textbf{952\,ms} & 25.8\% (31/120) \\
\texttt{Pipecat+Qwen-Plus} & 16.4\% & 57.5\% & \textbf{100.0\%} & 8.3\% & 2.863\,$\pm$\,.112 & 3174 / 3307\,ms & 0.8\% (1/120) \\
\bottomrule
\end{tabularx}
\vspace{1.4pt}%
\setlength{\tabcolsep}{2.6pt}%
\begin{tabularx}{\textwidth}{@{}>{\raggedright\arraybackslash}Xcccc@{}}
\multicolumn{5}{@{}l}{\textbf{Controlled Stress-Variant Breakdown (30 Episodes per Variant; 4-Gate Pass / State Gate Pass)}} \\
\midrule
\textbf{Voice Agent System} & \textbf{\texttt{V1\_clean}} & \textbf{\texttt{V2\_noisy\_15db}} & \textbf{\texttt{V3\_self\_repair}} & \textbf{\texttt{V4\_impatient}} \\
\midrule
\rowcolor{ndTealRow}\textbf{\texttt{ZhiVita-Pro}} & \textbf{73.3\%} / \textbf{76.7\%} & \textbf{66.7\%} / 66.7\% & \textbf{53.3\%} / 53.3\% & \textbf{50.0\%} / 50.0\% \\
\texttt{ZhiVita-Flash} & 63.3\% / 63.3\% & 56.7\% / 56.7\% & 40.0\% / 43.3\% & \textbf{50.0\%} / 50.0\% \\
\texttt{Qwen3.8-Flash-RT} & 36.7\% / 60.0\% & 50.0\% / 56.7\% & 46.7\% / 66.7\% & 23.3\% / 46.7\% \\
\texttt{Qwen3.5-Omni-RT} & 36.7\% / 46.7\% & 36.7\% / 53.3\% & 40.0\% / 46.7\% & 33.3\% / 46.7\% \\
\texttt{Qwen-Audio-3.1-Flash-RT} & 23.3\% / 70.0\% & 20.0\% / \textbf{70.0\%} & 43.3\% / \textbf{76.7\%} & 20.0\% / \textbf{53.3\%} \\
\texttt{GPT-RT-2.1} & 30.0\% / 40.0\% & 20.0\% / 30.0\% & 30.0\% / 30.0\% & 23.3\% / 30.0\% \\
\texttt{Pipecat+Qwen-Plus} & 3.3\% / 63.3\% & 0.0\% / 60.0\% & 0.0\% / 53.3\% & 0.0\% / \textbf{53.3\%} \\
\bottomrule
\end{tabularx}
\caption{Complete Tier~P3 breakdown across 120 episodes (5 industries $\times$ 6 archetypes $\times$ 4 controlled variants; 840 episodes across seven tool-enabled systems; `---' marks unlogged P3 \textbf{ITN CER} on \texttt{Qwen-Audio-3.1-Flash-RT}; deterministic oracle $=100\%$). \texttt{V4\_impatient} causes the steepest joint drop across all architectures, whereas 15\,dB acoustic noise (\texttt{V2\_noisy\_15db}) alone has a smaller impact on top full-duplex and E2E models. Multi-turn \textbf{ITN CER} applies the same spoken-numeral ITN as Table~\ref{tab:app_p2} across interactive episodes with barge-in overlap and 15\,dB noise (N/A where the API does not return transcripts). Because the binary \emph{Speech Gate} passes 100.0\% on five systems (99.2\% \texttt{Pipecat+Qwen-Plus}, 98.3\% \texttt{ZhiVita-Pro}), we report duration-weighted narrowband \textbf{Speech MOS} (Mean $\pm$ SD) predicted by UTMOSv2 as a continuous cross-system naturalness companion without imposing an arbitrary narrowband cutoff in 4-Gate Pass (8\,kHz PSTN bandwidth compresses absolute MOS scores relative to wideband speech).}
\label{tab:app_p3}
\endgroup
\end{table*}

\clearpage
\onecolumn
\section*{Authors}

\noindent\textbf{Project Leads:}
Wangda Zhu$^{1}$, Xinghua Jiang$^{2}$, Zheqian Chen$^{2}$

\vspace{6pt}
\noindent\textbf{Core Contributors}\\
\textit{The core contributors are listed in alphabetical order by last name:}\\
Jiaqiang Hong$^{2}$, Zhicheng Huang$^{2}$, Yuanyang Jin$^{2}$, Dongsen Liu$^{2}$, Qing Sun$^{2}$, Sitao Tan$^{2}$, Chenye Wang$^{2}$, Zetian Wang$^{1}$, Xi Wu$^{1}$, Luyao Yin$^{2}$, Yue Yuan$^{2}$, Zheyu Zhang$^{2}$

\vspace{8pt}
\noindent $^{1}$ The Hong Kong Polytechnic University\\
$^{2}$ Yiwise-Zhivita AgentLab

\end{document}